\documentclass[%
 reprint,
superscriptaddress,
nofootinbib,
 amsmath,amssymb,
 aps,
prd,
]{revtex4-2}

\usepackage{booktabs}
\usepackage{graphicx}%
\IfFileExists{submission_arxiv_2026Dec/main.tex}
  {\def\submissiondir{submission_arxiv_2026Dec/}}
  {\def\submissiondir{}}
\usepackage{dcolumn}%
\usepackage{bm}%
\usepackage{hyperref}%
\usepackage{mathtools}
\usepackage{xcolor}
\usepackage{hyperref}

\usepackage{tikz}

\usepackage{booktabs}
\usepackage{xspace}

\newtheorem{theorem}{Theorem}

\def\newacronym#1#2#3{\gdef#1{\gdef#1{#2\xspace}#3 (#2)\xspace}}
\def\bh#1{black hole#1 (BH#1)\gdef\bh{BH}}

\newacronym{\GR}{GR}{General Relativity}
\newacronym{\GW}{GW}{gravitational waves}
\def\QNM#1{quasi-normal mode#1 (QNM#1)\gdef\QNM{QNM}}
\newacronym{\LVK}{LVK}{LIGO-Virgo-KAGRA}
\newacronym{\BL}{BL}{Boyer-Lindquist}
\newacronym{\WKB}{WKB}{Wentzel--Kramers--Brillouin}
\newcommand{\RN}{Reissner--Nordstr\"{o}m\xspace}

\newacronym{\AD}{\ensuremath{\mathrm{AD}}}{Automatic differentiation}

\newacronym{\FD}{\ensuremath{\mathrm{FD}}}{finite differences}

\newacronym{\SGD}{\ensuremath{\mathrm{SGD}}}{stochastic gradient descent}

\newacronym{\NAG}{\ensuremath{\mathrm{NAG}}}{Nesterov accelerated gradient}

\newacronym{\BFGS}{\ensuremath{\mathrm{BFGS}}}{Broyden--Fletcher--Goldfarb--Shanno}

\newacronym{\LBFGS}{\ensuremath{\mathrm{L\text{-}BFGS}}}{\BFGS{} algorithm in its limited-memory form}

\newacronym{\Adam}{\ensuremath{\mathrm{Adam}}}{adaptive moment estimation}

\newacronym{\AdamW}{\ensuremath{\mathrm{AdamW}}}{\Adam{} with decoupled weight decay}

\newcommand{\Real}{\operatorname{Re}}
\newcommand{\Imag}{\operatorname{Im}}

\begin{document}

\title{Automatic Differentiation for  Black Hole Spectroscopy }

\author{D.~N.~Garzon }
\affiliation{
Department of Physics,
University of Illinois Urbana-Champaign,
Urbana, Illinois 61801, USA
}
\affiliation{
Illinois Center for Advanced Studies of the Universe,
University of Illinois Urbana-Champaign,
Urbana, Illinois 61801, USA
}
\affiliation{National Center for Supercomputing Applications, University of Illinois Urbana-Champaign, Urbana, IL, 61801, USA}

\author{Darwin Tallana}
\affiliation{
Department of Mathematics,
University of Colorado Boulder,
Boulder, Colorado 80309, USA
}

\begin{abstract}
Advances in black-hole observations call for reliable quasinormal-mode calculations in increasingly complex models and difficult parameter regimes, including near extremality. To tackle this challenge, we propose a pipeline that combines automatic differentiation with black-hole spectroscopy. We combine Leaver's continued-fraction method with automatic differentiation in PyTorch, formulating the frequency search as a minimization problem. We test the approach by calculating the quasinormal modes of Schwarzschild and Reissner--Nordström black holes. We compare gradients calculated with automatic differentiation against those calculated with finite differences and examine truncation-depth convergence, runtime, and sensitivity to initial guesses. Near extremality, our automatic-differentiation pipeline yields more accurate gradients than finite-difference pipelines and converges to the fundamental quasinormal frequency with less sensitivity to the initial guess. These results provide a basis for extending differentiable quasinormal-mode calculations to more complex black-hole models.
\end{abstract}

\maketitle

\section{Introduction}
\label{sec:introduction}

Gravitational-wave observations of binary mergers~\cite{LIGOScientific:2026wfs,LIGOScientific:2025slb,KAGRA:2021vkt,LIGOScientific:2016aoc} have opened new avenues for studying gravity, testing general relativity~\cite{LIGOScientific:2021sio,LIGOScientific:2025wao,LIGOScientific:2026oim,LIGOScientific:2016lio,Krishnendu:2021fga}, and probing fundamental physics~\cite{LIGOScientific:2021aug,LIGOScientific:2025csr,LIGOScientific:2017zic}. A binary \bh{} merger leaves a perturbed
remnant \bh{}, which relaxes toward equilibrium during ringdown.
At leading order, this relaxation is described by linear perturbations
of the final \bh{} spacetime. Imposing purely ingoing waves at the event horizon and purely outgoing waves at infinity defines a boundary-value problem whose characteristic oscillations are the \QNM{s}. The complex frequencies of these modes form a discrete spectrum. Computing these frequencies can become demanding in challenging regions of parameter space, for instance, near extremal charge in \RN{} \bh{s}~\cite{Leaver:1990zz,Richartz:2014jla}, near maximal spin in Kerr \bh{s}~\cite{Yang:2013uba,Cook:2014cta}, and at high overtone numbers~\cite{Berti:2004um,Saha:2025nsg}.\\

Leaver's continued-fraction method~\cite{Leaver:1985ax, Leaver:1990zz} is one approach to computing \QNM{} frequencies. The method uses a series expansion to describe the radial dependence of the perturbations. The series coefficients satisfy a three-term recurrence relation. The zeros of the resulting continued fraction are the \QNM{} frequencies. Near extremality, this continued fraction can require greater truncation
depths to converge~\cite{Leaver:1990zz}, and the root search requires
careful control of numerical settings and initial
guesses~\cite{Yang:2013uba}. The root search can instead be reformulated
as a minimization problem~\cite{garzon2026charged}. Gradient-based methods require derivatives of the function to be minimized. These derivatives are commonly approximated using \FD{}. The accuracy of the derivative estimates depends on the step size used in the approximation. \AD{}~\cite{baydin2018automatic} avoids this approximation. It applies the chain rule through the elementary operations of the truncated continued fraction and returns its derivative to working precision~\cite{griewank2008evaluating}.\\

\AD{} underlies gradient-based optimization in machine learning and is increasingly used in the physical sciences~\cite{carleo2019machine,Sapienza_2026,MODE:2023ekf}. Modern frameworks such as PyTorch combine \AD{} with established optimizers and GPU-compatible tensor operations~\cite{Paszke:2019xhz}. This allows us to compare several minimizers within one pipeline and extend the pipeline to support GPU acceleration.\\

In this paper, we combine \AD{} with Leaver's
continued-fraction method and apply the combined method to the axial
\QNM{s} of \RN{} \bh{s}, including the Schwarzschild limit.
In the tested cases, \AD{} yields more accurate gradients than the
\FD{} schemes considered, and near extremality the \AD{}
pipeline reaches the fundamental mode with less sensitivity to initial
guesses for the parameters tested. The document is organized as follows.
Section~\ref{sec:continued_fractions} introduces continued fractions and their connection to three-term recurrence relations, and
Sec.~\ref{sec:automatic_differentiation} presents the \AD{} implementation. Section~\ref{sec:applications:RN:BH} applies this
framework to the calculation of \QNM{s}.
Section~\ref{sec:numerical_results} presents the numerical results.
We first benchmark the computed frequencies against Leaver's tabulated
results and extend the analysis toward extremality. We then compare the
accuracy of derivatives computed with \AD{} and with \FD{}.
Finally, we compare the numerical pipelines in terms of runtime, truncation-depth
convergence, and sensitivity to initial guesses. We assess this sensitivity
through basins of convergence. Section~\ref{sec:summary_conclusions} summarizes our
results, limitations, and directions for further work.

Throughout this paper, we use geometrized units, $G=c=1$, and the
metric signature $(-+++)$.\par

\section{Continued Fractions}
\label{sec:continued_fractions}

In this section, we define continued fractions and summarize their connection to three-term recurrence relations. 

Continued fractions appear in several areas of mathematics, including number theory~\cite{jones1980analytic}, probability theory~\cite{pearce1989extended}, and $C^{*}$-algebra theory~\cite{effros1980approximately}.
                          To define a continued fraction, consider two sequences $\{e_i\}_{i=1}^{\infty} \subset \mathbb{C}\backslash\{0\}$ and $\{b_j\}_{j=0}^{\infty} \subset \mathbb{C}$, where $\mathbb{C}$ denotes the set of complex numbers. For each $N\geq 0$, we define the $N$th approximant associated with these sequences as

\begin{equation}\label{eq:approximant}
    \bar J_N = b_0+\cfrac{e_1}{b_1+\cfrac{e_2}{b_2+ \ddots +\cfrac{e_N}{b_N}}},
\end{equation}
with $\bar J_0\equiv b_0$. The corresponding infinite continued fraction is defined as $
\bar J \equiv \lim _{N \rightarrow \infty} \bar J_N
$ whenever the limit exists.

Continued fractions are closely related to three-term recurrence relations. This connection follows from Theorem~\ref{th:pincherle} (see Theorem 5.7 in Ref.~\cite{jones1980analytic}).

\begin{theorem}[Generalized Pincherle theorem]\label{th:pincherle}
Consider sequences $\{c_k\}_{k=1}^{\infty}\subset\mathbb{F}\backslash\{0\}$ and $\{d_k\}_{k=1}^{\infty}\subset\mathbb{F}$, where $\mathbb{F}$ is any normed field (in particular, $\mathbb{C}$), and let
\begin{equation}\label{eq:gen:three:rec}
    y_{k+1} = d_k{y_k} + c_{k}y_{k-1}, \quad k \geq 1,
\end{equation}
be a three-term recurrence relation in $\mathbb{F}$.

We say that a nonzero solution $\{h_k\}_{k=0}^{\infty}$, with $h_k \in \mathbb{F}$, is a minimal solution of Eq.~\eqref{eq:gen:three:rec} if the following limit holds for every other solution $\{p_k\}_{k=0}^{\infty}$ of Eq.~\eqref{eq:gen:three:rec} that is not a scalar multiple of $\{h_k\}_{k=0}^{\infty}$ (with $p_k \in \mathbb{F}$):
\begin{equation}\label{eq:minimal:solution}
    \lim_{k\to \infty} \frac{h_k}{p_k} = 0.
\end{equation}

If Eq.~\eqref{eq:gen:three:rec} has a minimal solution $\{h_k\}_{k=0}^{\infty}$ in the sense of Eq.~\eqref{eq:minimal:solution}, then
\begin{equation}\label{eq:recu:relation}
    \frac{h_m}{h_{m-1}} = -\cfrac{c_m}{d_m+\cfrac{c_{m+1}}{d_{m+1}+\ddots}}
\end{equation}
for $m\geq 1$ and $h_{m-1}\neq 0$.
\end{theorem}

Thus, Eq.~\eqref{eq:recu:relation} expresses the ratios of consecutive terms of a minimal solution as continued fractions built from the recurrence coefficients. Note that a solution of Eq.~\eqref{eq:gen:three:rec} is fixed, up to normalization,
by a starting condition that specifies the ratio of its first two terms.

Theorem~\ref{th:pincherle} is the key ingredient of Leaver's method for
computing \QNM{} frequencies. We apply this method in
Sec.~\ref{sec:applications:RN:BH}. Below, we summarize the steps of this
construction that will be useful when describing Leaver's method.\\

Let $\{h_k\}_{k=0}^{\infty}$ be the minimal solution of Eq.~\eqref{eq:gen:three:rec}, with
$h_0\neq 0$. Suppose the recurrence coefficients $c_k$ and $d_k$ in
Eq.~\eqref{eq:gen:three:rec} depend on a parameter $\omega$.
We also require the first two terms of the minimal solution
to satisfy the starting condition
\begin{equation}
\label{eq:starting_condition}
    h_1=d_0(\omega)h_0.
\end{equation}
Here, $d_0(\omega)$ is prescribed by the starting condition.
Setting $m=1$ in Eq.~\eqref{eq:recu:relation}
of Theorem~\ref{th:pincherle} gives
\begin{equation}
\label{eq:first_coefficient_ratio}
    \frac{h_1}{h_0}
    =-\cfrac{c_1(\omega)}
    {d_1(\omega)+\cfrac{c_2(\omega)}
    {d_2(\omega)+\ddots}}.
\end{equation}
Since the minimal solution is unique up to normalization,
this ratio is fixed by $\omega$. We therefore seek the
values of $\omega$ for which the continued fraction in
Eq.~\eqref{eq:first_coefficient_ratio} equals $d_0(\omega)$,
as required by Eq.~\eqref{eq:starting_condition}.

In Eq.~\eqref{eq:approximant}, we set $e_i=c_i(\omega)$
for $i\geq 1$ and $b_j=d_j(\omega)$ for $j\geq 0$.
By Eq.~\eqref{eq:first_coefficient_ratio}, the
corresponding infinite continued fraction becomes
$
    \bar J(\omega)
    = \lim_{N\to\infty}\bar J_N(\omega)
    = d_0(\omega)-\frac{h_1}{h_0}.
$
The starting condition in Eq.~\eqref{eq:starting_condition}
is therefore satisfied when $\bar J(\omega)=0$.
For numerical calculations, we truncate the continued
fraction at depth $N$ and solve
\begin{equation}\label{eq:jn_zero}
    \bar J_N(\omega)=0.
\end{equation}

We search for the values of $\omega$ that satisfy Eq.~\eqref{eq:jn_zero}, either directly with a root finder or by recasting the root search as a minimization problem, as described in Sec.~\ref{sec:automatic_differentiation}.

\section{Automatic Differentiation Framework}
\label{sec:automatic_differentiation}

To find the roots of Eq.~\eqref{eq:jn_zero} for a complex parameter $\omega$, we can consider  two real-valued objective functions,
\begin{equation}
\label{eq:objective_function}
\bar{\mathcal{L}}_N^{(p)}(\omega)
=
\left|\bar J_N(\omega)\right|^p,
\quad p\in\{1,2\}.
\end{equation}
The choices $p=1$ and $p=2$ correspond to the absolute and squared loss functions,
respectively. Both have global minima at the roots of $\bar J_N(\omega)$, so either can be used ~\cite{lindholm2022machine}. In this work, we use the absolute loss ($p=1$) in all
minimization runs. For simplicity, we write
$\bar{\mathcal{L}}_N(\omega)$ for
$\bar{\mathcal{L}}_N^{(1)}(\omega)$.

The two optimization variables are $\Real(\omega)$ and $\Imag(\omega)$, the real and imaginary parts of $\omega$, respectively. Gradient-based minimizers require the gradient
\begin{equation}
\label{eq:loss_gradient}
\nabla\bar{\mathcal{L}}_N(\omega)=
\left(
\frac{\partial\bar{\mathcal{L}}_N(\omega)}{\partial\Real(\omega)},
\frac{\partial\bar{\mathcal{L}}_N(\omega)}{\partial\Imag(\omega)}
\right).
\end{equation}
Among the different possible methods, symbolic differentiation \cite{baydin2018automatic} can provide explicit expressions for the derivatives, but the resulting expressions can become lengthy as the continued-fraction
depth increases. Alternatively, both gradient-based minimizers and root finders,
such as Newton-type and Powell hybrid methods, can use \FD{}
to approximate the required derivatives. However, the accuracy of these approximations depends on the
\FD{} step. Another possibility is \AD{}, also known as
algorithmic or computational differentiation. 

\AD{} evaluates the derivatives of a function by applying the chain rule to its elementary operations. It acts on the evaluation trace of the function, i.e., the ordered sequence of intermediate values and elementary operations generated during evaluation. Repeated application of the chain rule along this trace yields derivatives without an \FD{} step. These derivatives are free of \FD{} truncation error and accurate to working precision, i.e., subject only to floating-point error~\cite{griewank2008evaluating}. Because \AD{} acts directly on the sequence of operations, it can differentiate recursively evaluated functions~\cite{baydin2018automatic}, which makes it well suited to continued fractions.

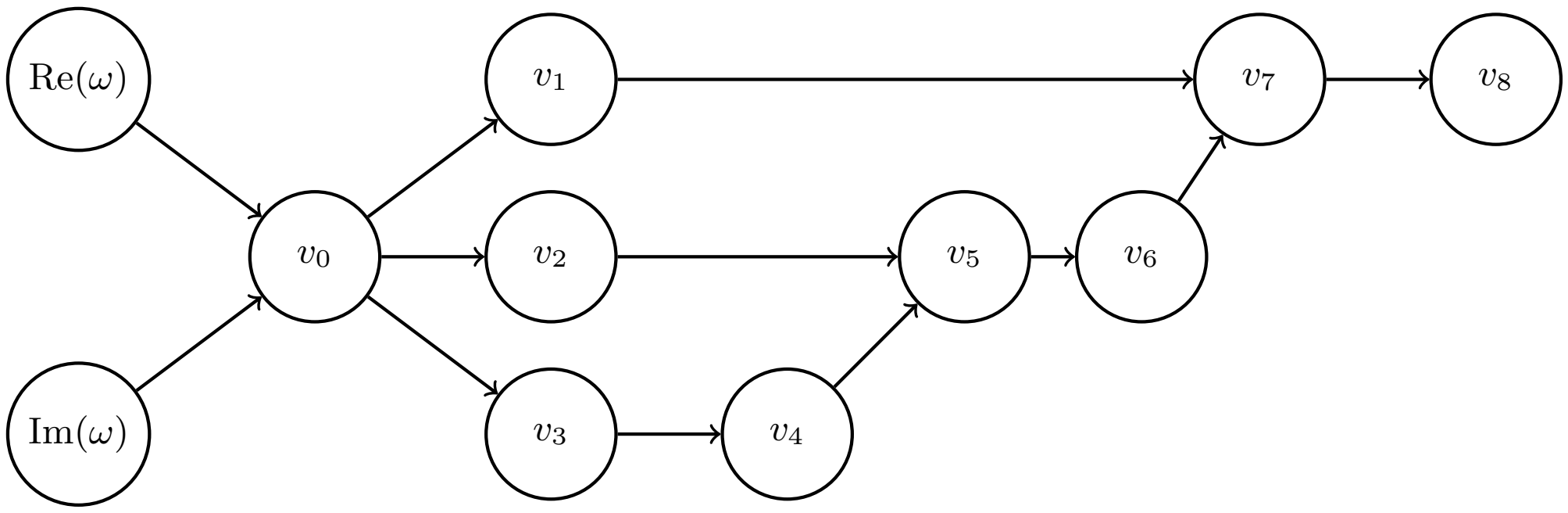
\begin{figure*}[t]
\centering
\begin{tikzpicture}[
    node distance=2cm,
    vertex/.style={circle, draw=black, thick, minimum size=1.1cm},
    source/.style={circle, draw=black, thick, minimum size=1.2cm},
    arrow/.style={->, thick}
]
\node[source] (wr) at (0,3) {$\Real(\omega)$};
\node[source] (wi) at (0,0) {$\Imag(\omega)$};
\node[vertex] (v0) at (2,1.5) {$v_0$};
\node[vertex] (v1) at (4,3) {$v_1$};
\node[vertex] (v2) at (4,1.5) {$v_2$};
\node[vertex] (v3) at (4,0) {$v_3$};
\node[vertex] (v4) at (6,0) {$v_4$};
\node[vertex] (v5) at (7.5,1.5) {$v_5$};
\node[vertex] (v6) at (9,1.5) {$v_6$};
\node[vertex] (v7) at (10,3) {$v_7$};
\node[vertex] (v8) at (12,3) {$v_8$};
\draw[arrow] (wr) -- (v0);
\draw[arrow] (wi) -- (v0);
\draw[arrow] (v0) -- (v1);
\draw[arrow] (v0) -- (v2);
\draw[arrow] (v0) -- (v3);
\draw[arrow] (v1) -- (v7);
\draw[arrow] (v2) -- (v5);
\draw[arrow] (v3) -- (v4);
\draw[arrow] (v4) -- (v5);
\draw[arrow] (v5) -- (v6);
\draw[arrow] (v6) -- (v7);
\draw[arrow] (v7) -- (v8);
\end{tikzpicture}
\caption{
Simplified computational graph for the absolute loss
$|\bar J_2(\omega)|=|b_0+1/(b_1+1/b_2)|$. Here,
$v_0=\omega=\Real(\omega)+i\Imag(\omega)$,
$v_1=b_0(\omega)=2\omega$,
$v_2=b_1(\omega)=\omega^2$, and
$v_3=b_2(\omega)=\omega+5$.
The continued fraction is evaluated through
$v_4=v_3^{-1}$,
$v_5=v_2+v_4$,
$v_6=v_5^{-1}$, and
$v_7=v_1+v_6$.
The final node is $v_8=|v_7|$ or $v_8=|v_7|^2$ for the squared loss.
This is a high-level computational graph example in which operations involving
complex variables are shown without an explicit decomposition of the variables
into their real and imaginary parts.
}
\label{comp_graph}
\end{figure*}

In \AD{} algorithms, the evaluation trace can be represented as a computational graph, a collection of nodes connected by directed edges. Each node represents an input, intermediate, or output variable, and each directed edge indicates that the value of one variable is used to compute another. Figure~\ref{comp_graph} shows an example of a simplified computational graph for the absolute loss
$|\bar J_2(\omega)|=|b_0+1/(b_1+1/b_2)|$, the absolute value of the approximant in Eq.~\eqref{eq:approximant} with $N=2$ and $e_1=e_2=1$. It illustrates an example of the evaluation trace of a short continued fraction, from the inputs $\Real(\omega)$ and $\Imag(\omega)$ to an illustrative absolute loss.

\section{Application to Reissner–Nordström Black Holes}\label{sec:applications:RN:BH}

In this section, we apply the continued-fraction method described in
Sec.~\ref{sec:continued_fractions} and the \AD{} framework described in
Sec.~\ref{sec:automatic_differentiation} to compute the \QNM{s} of a specific physical scenario:
\RN{} \bh{s}, including the Schwarzschild limit.

The static, spherically symmetric \RN{} background has the line element
\begin{equation}
\label{eq:rn_background_metric}
ds^2 = -f(r)\,dt^2+f(r)^{-1}\,dr^2+r^2d\Omega^2,
\end{equation}
where $d\Omega^2=d\theta^2+\sin^2\theta\,d\phi^2$ is the
line element on the unit two-sphere, with polar angle $\theta$
and azimuthal angle $\phi$. The metric function $f(r)$ is
given by
\begin{equation}
\label{eq:rn_metric_function}
f(r) = 1-\frac{1}{r}+\frac{Q^2}{r^2}.
\end{equation}
Here $Q=Q_{\rm dim}/(2M)$, $r=r_{\rm dim}/(2M)$, and
$t=t_{\rm dim}/(2M)$ are the dimensionless \bh{} charge, radial
coordinate, and time, respectively. The \bh{} mass is $M$.
The subscript ``dim'' denotes a dimensional quantity.
For \bh{} charges $0<|Q|<1/2$, the event and Cauchy
horizon radii are, respectively,
\begin{equation}
r_\pm=\frac{1\pm\sqrt{1-4Q^2}}{2}.
\label{eq:rn_horizon_radii}
\end{equation}
The value $Q^2=1/4$ corresponds to the extremal \RN{} solution,
in which the event and Cauchy horizons coincide. For charges
larger in magnitude than the extremal value, $Q^2>1/4$, no
horizons exist, and the spacetime admits a naked singularity.
In the Schwarzschild limit ($Q=0$), the only horizon is at $r_+=1$.

Following Leaver~\cite{Leaver:1990zz}, we consider linear axial
(odd-parity) perturbations of the metric and electromagnetic field on the
\RN{} background (see Appendix~\ref{app:physical_setup} for details) described by the line element in
Eq.~\eqref{eq:rn_background_metric}. We expand the axial metric perturbation in vector and tensor spherical harmonics,
$X_A^{\ell m}$ and $X_{AB}^{\ell m}$, and the electromagnetic perturbation
in vector spherical harmonics $X_A^{\ell m}$. Here,
$A,B\in\{\theta,\phi\}$ are angular indices. These harmonics are
constructed from the scalar spherical harmonics
$Y_{\ell m}$~\cite{Zerilli:1974ai,Liu:2025reu}, where $\ell$ and $m$
are the angular multipole and azimuthal indices, respectively.

The two perturbations
are coupled, but for multipole index $\ell\geq2$ the linearized
Einstein--Maxwell equations reduce to two decoupled master
equations~\cite{Moncrief:1975sb}; see also Eq.~(1) of Ref.~\cite{Leaver:1990zz}.
The gravitational-led and electromagnetic-led families become
purely gravitational and purely electromagnetic, respectively,
in the Schwarzschild limit ($Q=0$).
For $\ell=1$, only the electromagnetic-led equation remains.
We use the tortoise coordinate $r_*$, defined by
$dr_*/dr=1/f(r)$, where $f(r)$ is the metric function in
Eq.~\eqref{eq:rn_metric_function}.
The gravitational-led and electromagnetic-led master functions,
$\Psi_+$ and $\Psi_-$, respectively, satisfy
\begin{equation}
\label{eq:rn_time_master}
\left[-\partial_t^2+\partial_{r_*}^2-V_\pm(r)\right]\Psi_\pm(t,r)=0,
\end{equation}
where $V_\pm(r)$ are the effective potentials of the two families,
written out in Eq.~\eqref{eq:rn_effective_potentials}. With the
harmonic time dependence
\begin{equation}
\label{eq:rn_master_mode_ansatz}
\Psi_\pm(t,r)=e^{-i\omega t}Z_\pm(r),
\end{equation}
with dimensionless complex frequency $\omega$ and radial amplitudes
$Z_\pm(r)$, the master equations~\eqref{eq:rn_time_master} reduce to
the radial equations
\begin{equation}
\label{eq:rn_radial_master}
\frac{d^2 Z_\pm}{dr_*^2}+\left[\omega^2-V_\pm(r)\right]Z_\pm=0.
\end{equation}

To compute the \QNM{s}, we impose the following boundary conditions. We require purely ingoing waves at the event
horizon and purely outgoing waves at infinity. Because energy is lost into the horizon and radiated away to infinity, the system is dissipative. The boundary-value problem is therefore non-Hermitian, and the associated frequencies are complex. The real part sets the oscillation frequency, while the imaginary part determines the decay rate.

For $|Q|<1/2$, the radial equations~\eqref{eq:rn_radial_master},
written in the coordinate $r$, have a regular singular point
at the event horizon $r=r_+$. We therefore use a Frobenius
expansion about this point (see Chap.~3 of
Ref.~\cite{bender1999advanced}). We write the radial amplitudes,
up to normalization, as
\begin{equation}
\begin{aligned}
Z_\pm(r)
&=\frac{e^{i\omega r}}{r}(r-r_-)^{1+i\omega}
u^\sigma\sum_{k=0}^{\infty}a_k u^k,\\
u&=\frac{r-r_+}{r-r_-},
\qquad
\sigma=-\frac{i\omega r_+^2}{r_+-r_-},
\end{aligned}
\label{eq:rn_radial_series_main}
\end{equation}
where $r_\pm$ are given by Eq.~\eqref{eq:rn_horizon_radii},
and $a_k$ are the series coefficients for each family.
The expansion variable $u$ vanishes at the event horizon and tends to $1$ at
infinity. The factor $u^\sigma\sum_k a_k u^k$ is a \textit{Frobenius} series about the
event horizon.

Substituting the series
into the radial equations and collecting powers of $u$ gives a recurrence
relation for the coefficients $a_k$.\footnote{Leaver first obtains a
four-term recurrence and reduces it to three terms by Gaussian
elimination. A three-term recurrence can also be obtained directly with a
different ansatz~\cite{Kokkotas:2010zd,Konoplya:2013rxa}.} In its reduced
three-term form, it reads
\begin{subequations}
\label{eq:three_term_recurrence}
\begin{align}
\alpha_0 a_1+\beta_0 a_0 &= 0,\label{eq:rn_initial_relation}\\
\alpha_k a_{k+1}+\beta_k a_k+\gamma_k a_{k-1} &= 0,
\qquad k\geq1,\label{eq:rn_recurrence_step}
\end{align}
\end{subequations}
where the recurrence coefficients $\alpha_k(\omega)$, $\beta_k(\omega)$, and $\gamma_k(\omega)$ carry the
dependence on the complex frequency $\omega$.

The series in Eq.~\eqref{eq:rn_radial_series_main} converges at spatial
infinity ($u\to1$)  if
$\{a_k\}$ is the minimal solution of the
recurrence in Eq.~\eqref{eq:rn_recurrence_step}~\cite{Leaver:1985ax,Leaver:1990zz}.
For the minimal solution, Theorem~\ref{th:pincherle} expresses
the ratio $a_1/a_0$ as a continued fraction built from the
recurrence coefficients. The starting condition in
Eq.~\eqref{eq:rn_initial_relation} requires
$a_1/a_0=-\beta_0/\alpha_0$. Following the procedure described
in Sec.~\ref{sec:continued_fractions}, we equate these two
expressions for $a_1/a_0$ to obtain the characteristic equation $J(\omega)=0$.
Its roots are the \QNM{} frequencies. Truncating the continued fraction at depth $N$ gives
\begin{equation}
\label{eq:gen_continued_frac}
J_N(\omega) \equiv
\beta_0-\cfrac{\alpha_0\gamma_1}
{\beta_1-\cfrac{\alpha_1\gamma_2}
{\beta_2-\ddots-\cfrac{\alpha_{N-1}\gamma_N}{\beta_N}}}.
\end{equation}
Notice that if we set $b_j=-\beta_j/\alpha_j$ for $j\geq0$ and
$e_i=-\gamma_i/\alpha_i$ for $i\geq1$ in Eq.~\eqref{eq:approximant},
then $J_N(\omega)=-\alpha_0(\omega)\bar J_N(\omega)$.
The root condition in Eq.~\eqref{eq:jn_zero} therefore becomes $J_N(\omega)=0$.
We approximate the \QNM{} frequencies by
the zeros of $J_N(\omega)$. Following the $p=1$ prescription in
Eq.~\eqref{eq:objective_function}, we locate these zeros by minimizing the absolute loss
\begin{equation}
\label{eq:rn_absolute_loss}
\mathcal{L}_N(\omega) = |J_N(\omega)|
\end{equation}
using the \AD{} framework of Sec.~\ref{sec:automatic_differentiation}
and the following implementation.

\subsection{Architecture and Implementation of the Automatic Differentiation Pipeline}
\label{sec:architecture_implementation}

\AD is available in several machine-learning frameworks, including
TensorFlow~\cite{abadi2016tensorflow} and PyTorch~\cite{Paszke:2019xhz}.
To find a \QNM{} frequency, we minimize the loss in
Eq.~\eqref{eq:rn_absolute_loss}. At each iteration, the
algorithm updates the real and imaginary parts of the
frequency $\omega$ using the gradient
\begin{equation}
\label{eq:rn_loss_gradient}
\nabla\mathcal{L}_N(\omega)=
\left(
\frac{\partial\mathcal{L}_N(\omega)}{\partial\Real(\omega)},
\frac{\partial\mathcal{L}_N(\omega)}{\partial\Imag(\omega)}
\right).
\end{equation}
PyTorch computes the gradient in Eq.~\eqref{eq:rn_loss_gradient}
using reverse-mode \AD{} with a forward evaluation and a backward pass.
During the forward evaluation, PyTorch evaluates the loss function and records the tensor operations in a dynamic computational graph. In the backward pass, derivatives of the output with respect to the intermediate variables are propagated backward through the graph from the output to the inputs using the chain rule. Reverse mode is well suited to this problem because the loss function has more inputs than outputs~\cite{baydin2018automatic}.

We represent the recurrence coefficients $\alpha_k$, $\beta_k$,
and $\gamma_k$ of Eq.~\eqref{eq:rn_recurrence_step} as PyTorch tensors
and use tensor operations to evaluate the continued fraction
$J_N(\omega)$ in Eq.~\eqref{eq:gen_continued_frac} at truncation depth $N$. We use CPU-only PyTorch 2.6.0, with real and complex tensors
represented in double precision by \texttt{torch.float64}
and \texttt{torch.complex128}, respectively.

\section{Numerical Results}
\label{sec:numerical_results}
For the \AD{} calculations, we compute the \QNM{} frequencies
by minimizing the absolute loss in Eq.~\eqref{eq:rn_absolute_loss}
with the PyTorch implementation described in
Sec.~\ref{sec:architecture_implementation}.
Throughout this section, $J_N(\omega)$ denotes the truncated
continued fraction in Eq.~\eqref{eq:gen_continued_frac}.
For the two families introduced in Sec.~\ref{sec:applications:RN:BH},
we use $i=1$ for the electromagnetic-led family and $i=2$ for the
gravitational-led family.
Unless otherwise specified, we consider gravitational quadrupolar
perturbations, $(\ell,i)=(2,2)$, of a \RN{} \bh{}.

We benchmark our implementation against Leaver's
results~\cite{Leaver:1990zz}. We assess derivative accuracy,
optimizer performance, convergence with truncation depth,
and sensitivity to initial guesses, with particular attention
to the near-extremal regime.

\subsection{Reissner--Nordström  Benchmark}
\label{sec:schwarzschild_benchmark}

As an initial validation, we compute fundamental \QNM{} frequencies\footnote{Throughout this work, “fundamental” denotes the least-damped mode within the damped branch of the Reissner–Nordström spectrum. The zero-damped branch is not considered here.}
of the electromagnetic-led dipole branch ($(\ell,i)=(1,1)$) and
the gravitational-led quadrupole branch ($(\ell,i)=(2,2)$) for the
\RN{} \bh{} described in
Sec.~\ref{sec:applications:RN:BH}.
For this benchmark, we minimize the absolute loss in
Eq.~\eqref{eq:rn_absolute_loss} using the \LBFGS{}, one of the
gradient-based optimizers available in PyTorch
(see Appendix~\ref{app:sub:LBFGS} for  \LBFGS{} details).
In all \LBFGS{} calculations, we compute the loss gradient using \AD{}.
We compare the resulting frequencies with those in Table~I of
Ref.~\cite{Leaver:1990zz}. Leaver found the roots of the continued fraction using
MINPACK's \texttt{HYBRD} routine. This routine implements
a modified version of Powell's hybrid method and estimates
the Jacobian using \FD{}.

Leaver used 313 terms of the continued fraction to compute the
fundamental gravitational quadrupole frequency at \bh{} charge
$Q=0.49995$~\cite{Leaver:1990zz}. For comparison, we evaluate the
continued fraction in Eq.~\eqref{eq:gen_continued_frac} at a fixed
truncation depth $N=313$ for all entries in
Table~\ref{tab:adcf_leaver_validation}. This table shows agreement with Leaver's reported
digits for most configurations. At the \bh{} charge
$Q=0.4995$, the differences remain below $10^{-5}$, while at the more
near-extremal \bh{} charge $Q=0.49995$, the largest absolute difference
in the real part of the frequency, $\Delta_R$, is of order $10^{-4}$ for $(\ell,i)=(1,1)$.

To better understand the differences from Leaver's tabulated
frequencies near extremality, we examine how the computed
frequencies depend on truncation depth and on the numerical search
procedure.


\begin{table*}[t]
\centering
\caption{
Comparison of selected fundamental \RN{} quasinormal-mode frequencies
with Leaver's results (Table~I of Ref.~\cite{Leaver:1990zz}).
We consider the electromagnetic-led dipole, $(\ell,i)=(1,1)$, and
the gravitational-led quadrupole, $(\ell,i)=(2,2)$. We use the \AD{}
implementation described in Sec.~\ref{sec:architecture_implementation}
with the \LBFGS{} optimizer and a fixed truncation depth $N=313$.
Leaver's tabulated parameter $\rho=-i\omega$ gives the
reference frequency $\omega_{\rm L}=i\rho$. The columns $\Delta_R$
and $\Delta_I$ give the component-wise absolute differences,
$\Delta_R=|\Real(\omega_{\rm AD})-\Real(\omega_{\rm L})|$ and
$\Delta_I=|\Imag(\omega_{\rm AD})-\Imag(\omega_{\rm L})|$.
Leaver's frequencies are tabulated to five decimal places.
Differences below the corresponding rounding scale cannot be interpreted
as estimates of the numerical error.
}
\label{tab:adcf_leaver_validation}
\scriptsize
\begin{tabular}{c cccc cccc}
\toprule
& \multicolumn{4}{c}{$(\ell,i)=(1,1)$}
& \multicolumn{4}{c}{$(\ell,i)=(2,2)$} \\
\cmidrule(lr){2-5}
\cmidrule(lr){6-9}
Charge $Q$
& $\Real(\omega_{\rm AD})$
& $\Imag(\omega_{\rm AD})$
& $\Delta_R$
& $\Delta_I$
& $\Real(\omega_{\rm AD})$
& $\Imag(\omega_{\rm AD})$
& $\Delta_R$
& $\Delta_I$ \\
\midrule

$0$
& $0.49652652828$
& $-0.18497543590$
& $3.47\times10^{-6}$
& $4.56\times10^{-6}$
& $0.74734336871$
& $-0.17792463094$
& $3.37\times10^{-6}$
& $4.63\times10^{-6}$ \\

$0.2$
& $0.52384347870$
& $-0.18831190540$
& $3.48\times10^{-6}$
& $1.91\times10^{-6}$
& $0.75687377532$
& $-0.17879622817$
& $3.78\times10^{-6}$
& $3.77\times10^{-6}$ \\

$0.4$
& $0.64698719694$
& $-0.19654499906$
& $2.80\times10^{-6}$
& $5.00\times10^{-6}$
& $0.80243437093$
& $-0.17928646006$
& $4.37\times10^{-6}$
& $3.54\times10^{-6}$ \\

$0.495$
& $0.84278824380$
& $-0.17420231127$
& $1.76\times10^{-6}$
& $2.31\times10^{-6}$
& $0.85859358676$
& $-0.16853188817$
& $3.59\times10^{-6}$
& $1.89\times10^{-6}$ \\

$0.4995$
& $0.86061939271$
& $-0.16775967342$
& $6.07\times10^{-7}$
& $3.27\times10^{-7}$
& $0.86226671759$
& $-0.16708927973$
& $3.28\times10^{-6}$
& $9.28\times10^{-6}$ \\

$0.49995$
& $0.86247853252$
& $-0.16687392416$
& $3.51\times10^{-4}$
& $1.39\times10^{-5}$
& $0.86197271357$
& $-0.16729491384$
& $1.27\times10^{-5}$
& $4.91\times10^{-6}$ \\

\bottomrule
\end{tabular}
\end{table*}
\subsubsection{Near-Extremal Black-Hole Benchmark and Extension}
\label{sec:extremal_benchmark}

We extend the analysis to the near-extremal regime, where the
dimensionless \bh{} charge $Q$ approaches $1/2$. This regime provides a
natural stress test of the numerical pipeline, since the continued-fraction
calculation becomes more sensitive to truncation depth and harder to converge~\cite{Leaver:1990zz}.
\begin{figure*}[t]
    \centering
    \begin{tabular}{@{}cc@{}}
        \includegraphics[width=0.499\textwidth]{\submissiondir 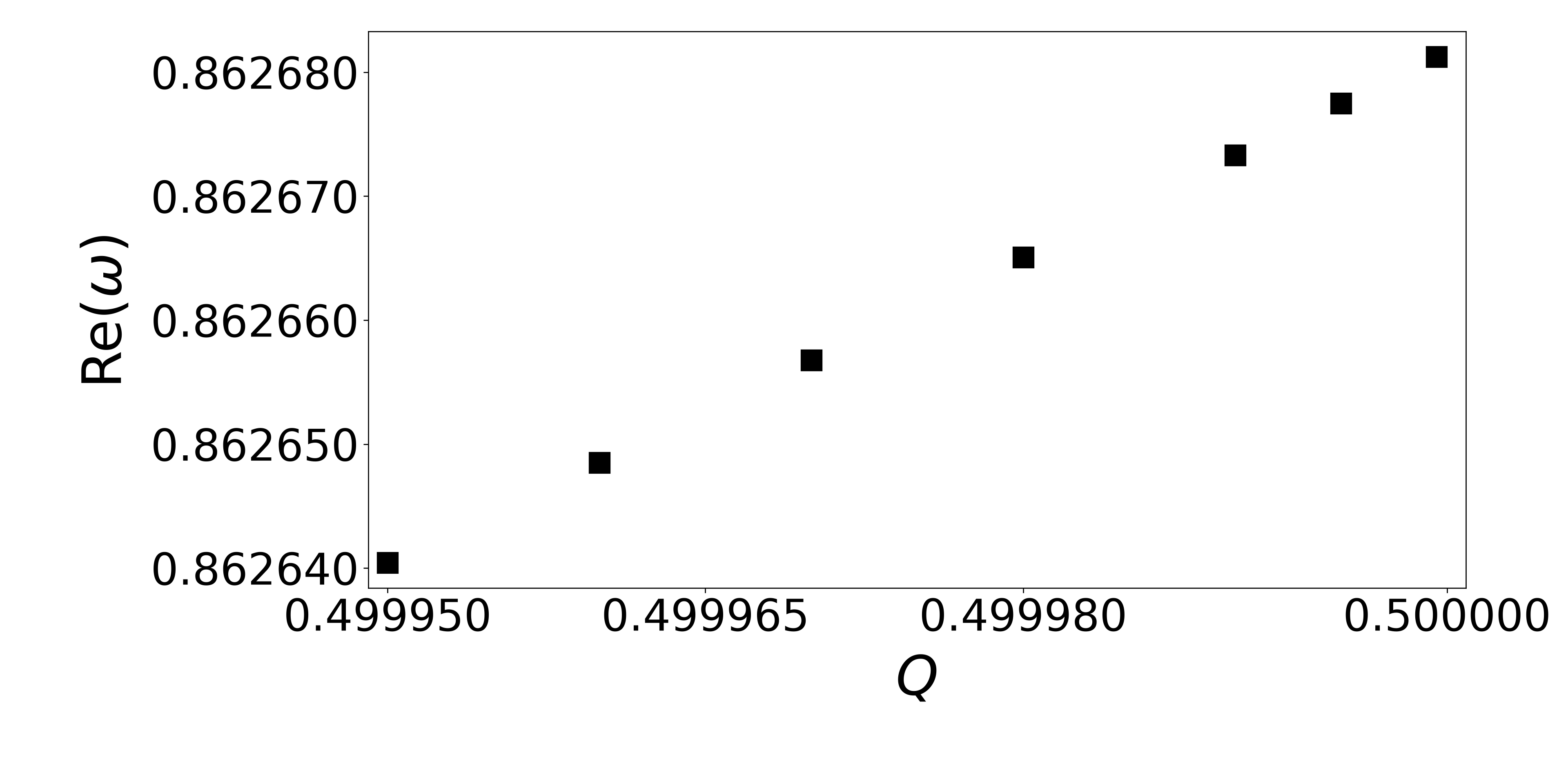}&
        \includegraphics[width=0.499\textwidth]{\submissiondir 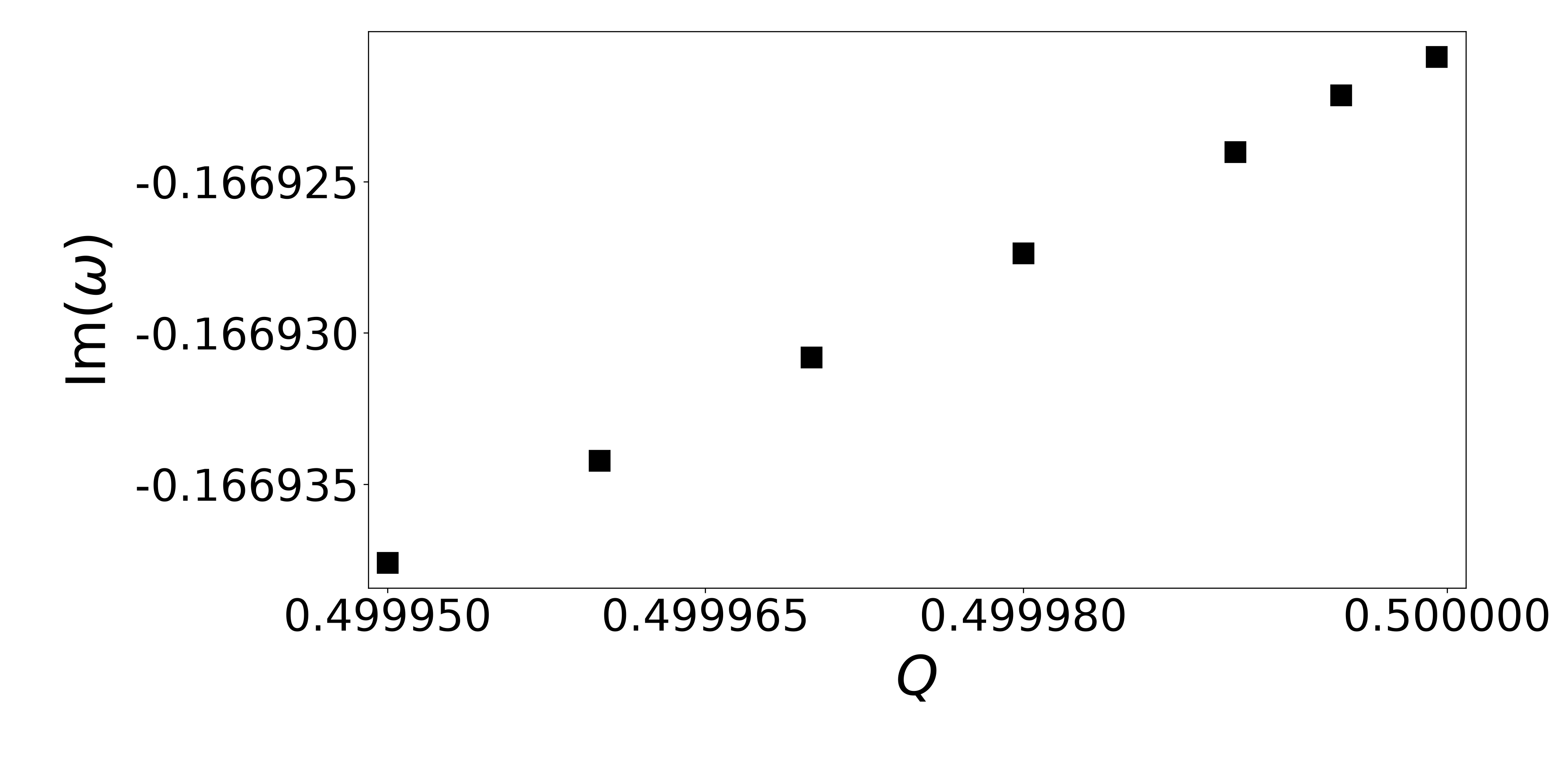}\end{tabular}

    \caption{
    Real (left) and imaginary (right) parts of the fundamental
    quasinormal-mode frequency as functions of the \bh{} charge $Q$
    in the near-extremal regime. The calculation uses truncation depth
    $N=15000$ and the seven sampled charges
    $Q\in\{0.49995,0.49996,0.49997,0.49998,0.49999,0.499995,
    0.4999995\}$. The frequencies were obtained using the \AD{} implementation
    described in Sec.~\ref{sec:architecture_implementation} and the
    \LBFGS{} optimizer for the gravitational-led family with angular
    multipole index $\ell=2$ and branch label $i=2$.
    }
    \label{fig:extremal_qnm_vs_Q}
\end{figure*}

Figure~\ref{fig:extremal_qnm_vs_Q} shows the dependence of the fundamental
quasinormal-mode frequency obtained with \LBFGS{} on the \bh{} charge $Q$
in the near-extremal regime. As the \bh{} charge $Q$ increases across the sampled values,
the real part of the fundamental \QNM{} frequency increases
monotonically, while its imaginary part becomes monotonically less
negative. The mode therefore decays more slowly. Across the range of parameters considered, \LBFGS{} consistently recovers the expected quasinormal-mode branch without numerical failures or apparent root switching.

\subsection{Derivative Information}\label{subsec:deriv_information}

As discussed in Sec. \ref{sec:automatic_differentiation}, the numerical root-search and
optimization procedures considered here require derivative information.
We therefore examine whether \AD provides more accurate derivatives of the
absolute loss $\mathcal{L}_N(\omega)$ in Eq.~\eqref{eq:rn_absolute_loss}
than \FD{} for the same truncated continued-fraction function
$J_N(\omega)$. The benchmark uses
angular multipole index $\ell=2$ and gravitational sector $i=2$.\\

We first construct an independent reference gradient,
$(\nabla \mathcal{L}_N(\omega))_{\mathrm{ref}}$, against which the derivatives obtained
with both \AD and \FD{} can be compared.

For the continued fraction truncated at depth $N$, the reference gradient of the loss,
\begin{equation}
(\nabla \mathcal{L}_N(\omega))_{\mathrm{ref}}
\equiv
\left(
\frac{\partial \mathcal{L}_N(\omega)}{\partial \Real(\omega)},
\frac{\partial \mathcal{L}_N(\omega)}{\partial \Imag(\omega)}
\right)_{\mathrm{ref}},
\end{equation}
was computed using direct differentiation. Specifically, the recurrence
coefficients were differentiated analytically with respect to the frequency
parameter, and these derivatives were propagated through the continued-fraction recursion using the common chain rule. We
evaluated the reference gradient using 100-digit arbitrary-precision
arithmetic. For all the input constants (e.g., \bh{} charge $Q$), we used the same double-precision
(64-bit) values as in the PyTorch calculation.
This construction is independent of both the PyTorch \AD implementation and
the \FD{} derivative calculation and therefore provides a
high-precision reference against which their accuracy can be assessed.
A natural question is why direct differentiation is not used for the full
numerical pipeline. While it provides an excellent high-precision benchmark,
it requires problem-specific derivative expressions to be derived and
implemented explicitly. 

Once the reference gradient is established, we quantify the accuracy of a
given derivative evaluation using the relative gradient error
\begin{equation}
\label{eq:gradient_error}
\epsilon_{\nabla}
\equiv
\frac{
\left\|
\nabla \mathcal{L}_N(\omega)
-
(\nabla \mathcal{L}_N(\omega))_{\mathrm{ref}}
\right\|
}{
\left\|
(\nabla \mathcal{L}_N(\omega))_{\mathrm{ref}}
\right\|
},
\end{equation}
where  
\begin{equation}
\nabla\mathcal{L}_N(\omega)
=
\left(
\frac{\partial\mathcal{L}_N(\omega)}{\partial\Real(\omega)},
\frac{\partial\mathcal{L}_N(\omega)}{\partial\Imag(\omega)}
\right)
\end{equation}
is the two-component gradient evaluated using either \AD{} or an
\FD{} approximation,
$(\nabla\mathcal{L}_N(\omega))_{\mathrm{ref}}$ is the independently constructed
high-precision reference gradient, and the notation $\|\mathbf{v}\|$ denotes
the Euclidean norm. 
 Consequently,
$\epsilon_{\nabla}$ is dimensionless and measures the combined relative
error in both components of the gradient. This definition allows the
gradients obtained with \AD{} and \FD{} to be compared
against the same reference.

We compare three \FD{} approximations~\cite{Driscoll_2017} to the gradient of
the loss in Eq.~\eqref{eq:rn_absolute_loss}. For a real frequency step $h$,
the first-order forward difference (\FD{}1) is
\[
\frac{\partial \mathcal{L}_N(\omega)}{\partial \Real(\omega)}
\approx \frac{\mathcal{L}_N(\omega+h)-\mathcal{L}_N(\omega)}{h},
\]
with truncation error $\mathcal O(h)$. The second-order centered difference (\FD{}2) is
\[
\frac{\partial \mathcal{L}_N(\omega)}{\partial \Real(\omega)}
\approx
\frac{
\mathcal{L}_N(\omega+h)
-
\mathcal{L}_N(\omega-h)
}{2h},
 \]
with truncation error $\mathcal O(h^2)$. The third-order forward difference (\FD{}3) is
\begin{equation*}
\begin{split}
& \frac{\partial \mathcal{L}_N(\omega)}{\partial \Real(\omega)} \approx \frac{1}{6h} \Big( -11\mathcal{L}_N(\omega) \\
& \qquad + 18\mathcal{L}_N(\omega+h) - 9\mathcal{L}_N(\omega+2h) \\
& \qquad +2\mathcal{L}_N(\omega+3h) \Big),
\end{split}
\end{equation*}
with truncation error $\mathcal O(h^3)$.
For the derivative with respect to $\Imag(\omega)$, we take the same
steps along the imaginary axis, holding $\Real(\omega)$ fixed.

Each of the three formulas (\FD{}1, \FD{}2, and \FD{}3) samples the loss
$\mathcal{L}_N(\omega)$ at a distinct set of frequencies called its \emph{stencil}. For each stencil, we first scan the step size $h$ over several
orders of magnitude. We then test more closely spaced values of $h$ around the step
size that gave the smallest relative gradient error $\epsilon_{\nabla}$ in the initial scan.

\begin{figure*}[tb]
    \centering
    \includegraphics[width=0.9\textwidth]{\submissiondir 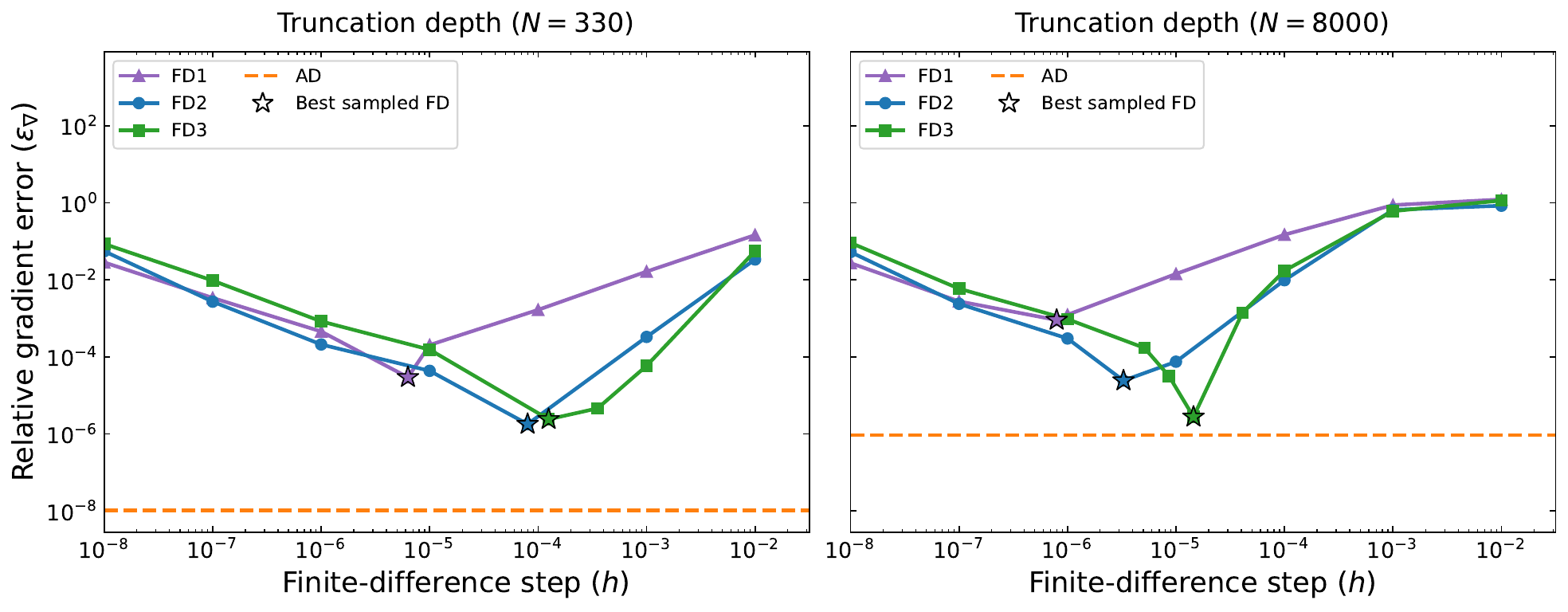}
    \caption{
Relative gradient error $\epsilon_{\nabla}$ (Eq.~\eqref{eq:gradient_error})
for the absolute loss in Eq.~\eqref{eq:rn_absolute_loss}.
We compare \AD{} (orange dashed line) with first-order forward
(\FD{}1, purple triangles), second-order centered (\FD{}2, blue circles),
and third-order forward (\FD{}3, green squares) differences.
For each stencil, a solid curve connects the errors at selected step sizes
$h$, and a star marks the smallest error in the full scan.
The \bh{} charge is $Q=0.499995$, and the frequency is
$\omega=0.8626-0.1666i$. The truncation depths are $N=330$ (left)
and $N=8000$ (right).
}\label{fig:derivative_accuracy}
\end{figure*}

Figure~\ref{fig:derivative_accuracy} shows the relative error $\epsilon_{\nabla}$
in the loss gradient computed with \FD{}1, \FD{}2, \FD{}3, and \AD{} at near-extremal
\bh{} charge $Q=0.499995$. At each truncation depth, $N=330$ or $N=8000$,
we compare each computed gradient with the same high-precision reference
gradient using Eq.~\eqref{eq:gradient_error}.
All three schemes exhibit the
expected competition between \FD{} approximation error at large $h$ and
floating-point cancellation at small $h$. The smallest sampled error occurs
at an intermediate step size for each stencil.

At both depths, \FD{}1 has the largest minimum error, and \AD{} yields the
smallest gradient error. At the smaller truncation depth, $N=330$, the
optimized \FD{}2 and \FD{}3 errors are both of order $10^{-6}$, with \FD{}2
attaining a slightly smaller minimum. Although \FD{}3 has a higher formal
truncation order, its one-sided stencil combines several function
evaluations with large alternating coefficients and can therefore be more
susceptible to round-off amplification. Consequently, \FD{}3 is not uniformly
more accurate than \FD{}2 for every value of $h$. The \AD{} error at $N=330$
is of order $10^{-8}$, approximately two orders of magnitude below the best
\FD{} result.

At $N=8000$, \FD{}3 reaches an error in the lower $10^{-6}$ range and
outperforms \FD{}2, whose minimum remains of order $10^{-5}$. The \AD{} error
lies in the upper $10^{-7}$ range and is therefore approximately a factor
of three smaller than the best \FD{}3 result.

Note that \AD{} yields a smaller error for $N=330$ than for $N=8000$. One possible reason for this discrepancy is that, while \AD{} computes derivatives at machine precision, numerical errors can accumulate due to the increase in complexity of the continued fraction as
$N$ increases (see also Ref.~\cite{griewank2012numerical} for a rigorous analysis of the numerical stability of \AD{}).

\subsection{Truncation-Depth Convergence}
\label{subsec:truncation_depth_convergence}

Having compared \AD{} and \FD{} for computing derivatives of the loss
in Sec.~\ref{subsec:deriv_information}, we now examine how the computed frequencies
converge as the continued-fraction truncation depth $N$ increases. We first compare frequency errors and runtimes across four search methods
(Sec.~\ref{subsec:ad_optimizer_comparison}). We then examine how convergence with \LBFGS{} changes
as the \bh{} charge approaches extremality (Sec.~\ref{subsubsec:ad_fd_comparison}).

\subsubsection{Comparison of Optimization Strategies Using Automatic Differentiation}
\label{subsec:ad_optimizer_comparison}
We investigate how the choice of numerical search strategy affects the
observed convergence. We compare four pipelines. The \FD{} pipeline
uses SciPy's Powell hybrid (HYBR) root finder. The three \AD{}-based
pipelines differ in the optimizer used to
minimize $\mathcal{L}_N(\omega)$. Rather than exhaustively testing all
optimization algorithms available in PyTorch, we select three representative
strategies that differ in how they use gradient information.

We consider \NAG{} as a momentum-based
first-order method. In our implementation, \NAG{} is constructed using
PyTorch's \SGD{} optimizer with momentum and the Nesterov option
enabled. Despite the name, each update uses the full gradient of the loss in Eq.~\eqref{eq:rn_absolute_loss}
with respect to the two optimization variables, $\Real(\omega)$ and $\Imag(\omega)$.
For simplicity, we retain the label \SGD{}.
AD~\SGD{} minimizes $\mathcal{L}_N(\omega)$ with momentum $0.5$ and the
learning-rate schedule described in Appendix~\ref{app:sub:optimizers:SGD}.

We additionally consider \AdamW{} as a representative adaptive first-order
method. We use PyTorch's built-in \AdamW{} optimizer with zero weight
decay, which reduces the update rule to that of \Adam{}.
For the plotted results, we minimize $\mathcal{L}_N(\omega)$ using the
learning-rate schedule described in Appendix~\ref{app:sub:optimizers:AdamW}.

Finally, we consider \LBFGS{}. This quasi-Newton method obtains
approximate second-order information from previous parameter
updates and the corresponding changes in the gradient. The limited-memory
aspect of \LBFGS{} is not essential in the present low-dimensional problem.
Its relevance here instead arises from the approximate curvature information
constructed from the history of gradients and parameter updates, which
distinguishes it from the two purely first-order optimization strategies
considered above. \LBFGS{} minimizes $\mathcal{L}_N(\omega)$ using
the learning-rate schedule described in
Appendix~\ref{app:sub:LBFGS}.

The three AD-based optimizers use the external stopping criterion
$\mathcal{L}_N(\omega)<10^{-10}$. The \FD{} pipeline calculates the roots of $ J_N(\omega)=0$ using SciPy's HYBR root solver, with
a native tolerance of $10^{-10}$ and a maximum of 1000 function evaluations.\footnote{This native tolerance is not a residual acceptance threshold.}

For each pipeline, we compare the frequency $\omega_N$ at depth $N$ with
$\omega_{N,\max}$, the frequency obtained with the same pipeline at the largest
depth $N_{\max}$ used in the comparison. Here, $N_{\max}=5000$. For the real part of the frequency, the absolute error is
\begin{equation}
E^{\rm Re}_{\rm abs}
=
\left|
\Real(\omega_N)-\Real(\omega_{N,\max})
\right| .
\label{eq:error_abs_real}
\end{equation}
The corresponding relative error is
\begin{equation}
E^{\rm Re}_{\rm rel}
=
\frac{
\left|
\Real(\omega_N)-\Real(\omega_{N,\max})
\right|
}{
\left|
\Real(\omega_{N,\max})
\right|
} .
\label{eq:error_rel_real}
\end{equation}
The errors in the imaginary part are defined analogously by replacing $\Real(\omega)$ with $\Imag(\omega)$ in Eqs.~\eqref{eq:error_abs_real} and~\eqref{eq:error_rel_real}.

\begin{figure}
    \centering
    \includegraphics[width=0.99\columnwidth]
    {\submissiondir figures/error\_vs\_time\_4minimizers\_Q\_0p495\_real.png}
    \vspace{0.5em}
    \includegraphics[width=0.99\columnwidth]
    {\submissiondir figures/error\_vs\_time\_4minimizers\_Q\_0p495\_imag.png}
\caption{
Absolute (black dashed curves) and relative (red dotted curves) errors
(Eqs.~\eqref{eq:error_abs_real} and~\eqref{eq:error_rel_real},
respectively, applied to each frequency component) of the real part
$\Real(\omega)$ (top) and imaginary part $\Imag(\omega)$ (bottom)
as functions of runtime at \bh{} charge $Q=0.495$.
\AdamW{} (triangles), \LBFGS{} (plus signs), \SGD{} (circles), and
the \FD{} root search (squares) each use their own reference frequency
$\omega_{N,\max}$ at $N_{\max}=5000$.\textsuperscript{\ref{fn:zero_log_error}}
The sampled truncation depths are $N\in\{100,300,500,700,900,3000\}$.
Points are connected in order of increasing truncation depth.
The three AD-based optimizers minimize
$\mathcal{L}_N(\omega)=|J_N(\omega)|$ (Eq.~\eqref{eq:rn_absolute_loss}).
}
\label{fig:error_vs_time_minimizers_Q_0p495_real}
\end{figure}

Figure~\ref{fig:error_vs_time_minimizers_Q_0p495_real} compares runtime
with the convergence errors in the real and imaginary frequency
components at \bh{} charge $Q=0.495$, measured relative to each
pipeline's own reference frequency $\omega_{N,\max}$ at $N_{\max}=5000$.%
\begingroup
\renewcommand{\thempfn}{\ensuremath{\dagger}}%
\footnote{\label{fn:zero_log_error}When a frequency component matches its reference
value at the stored precision, the difference is zero and cannot appear
on a logarithmic axis.}%
\endgroup\space The \FD{} pipeline has the shortest runtimes. For most displayed depths, \LBFGS{} and \AD{}~\AdamW{} have
comparable runtimes and are faster than AD~\SGD{}.  The first author of this paper also used \LBFGS{} in
Ref.~\cite{garzon2026charged} for the AD-coupled continued-fraction
implementation. Because the objectives and stopping rules are not identical,
this figure should be interpreted as an end-to-end comparison of the stated
pipelines rather than as an isolated comparison of optimizer algorithms.

The reported runtimes depend on the computing platform and the chosen optimizer parameters. Different hardware or more extensive parameter tuning may change these times. Exhaustive parameter tuning is beyond the scope of this article and left for future work.

\subsubsection{Convergence of Minimization with Automatic Differentiation and Root Finding with Finite Differences}\label{subsubsec:ad_fd_comparison}

\begin{figure*}[t]
    \centering
    \makebox[\textwidth][c]{%
        \includegraphics[width=0.35\textwidth]{\submissiondir 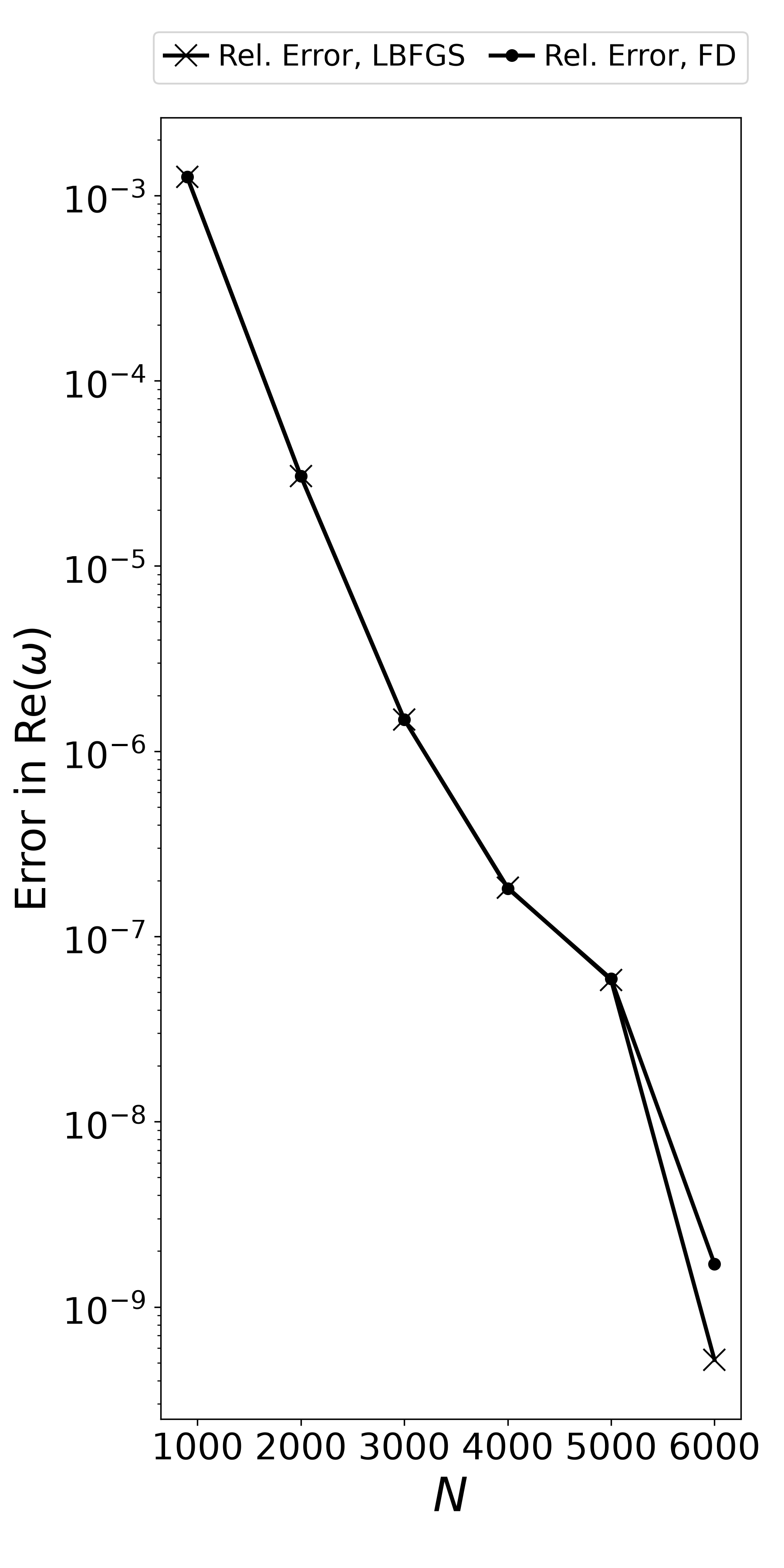}%
        \includegraphics[width=0.35\textwidth]{\submissiondir 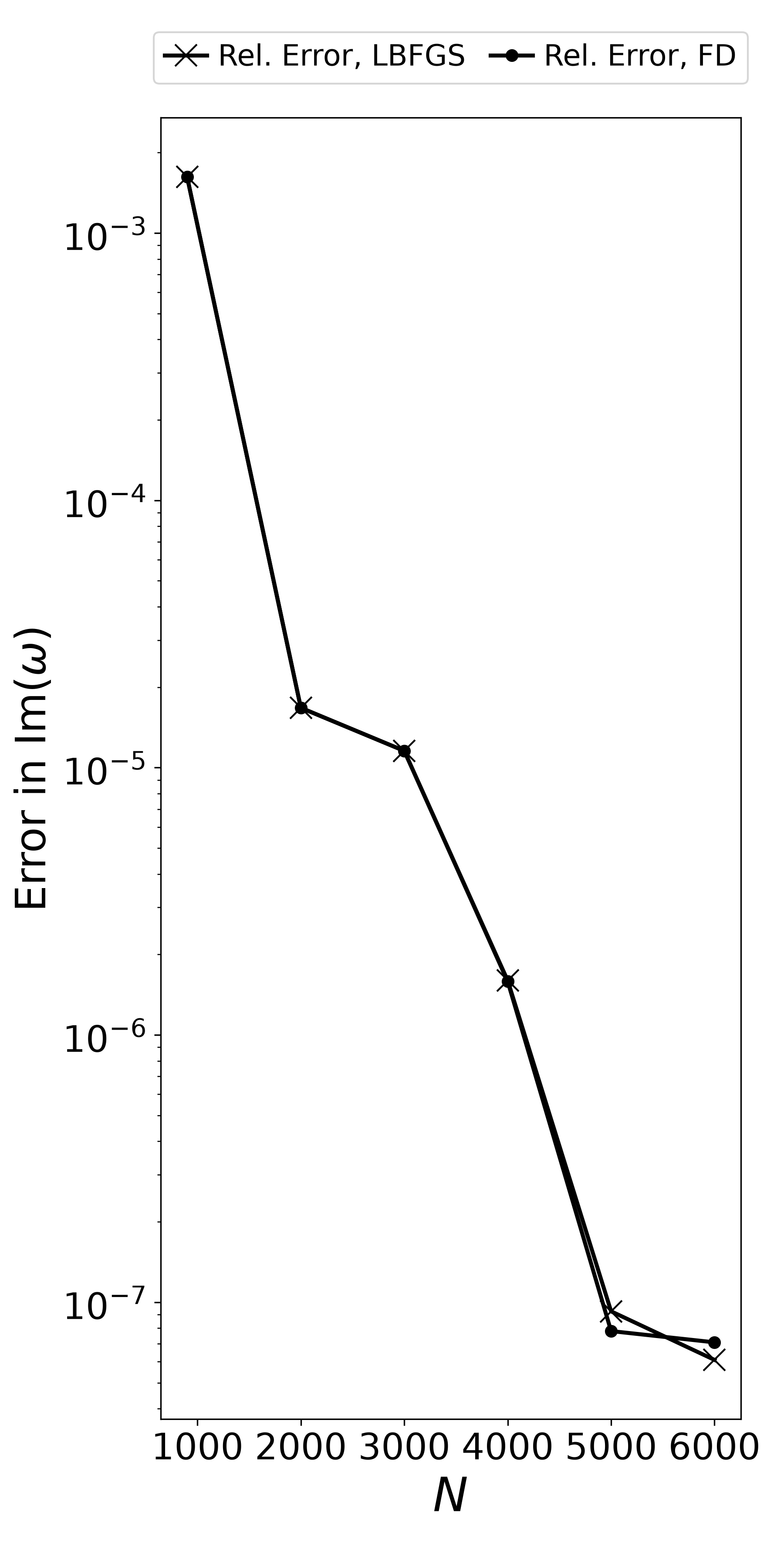}%
    }

    \caption{
    Relative errors (Eq.~\eqref{eq:error_rel_real} applied to each
    frequency component) in the real part $\Real(\omega)$ (left)
    and imaginary part $\Imag(\omega)$ (right) for \LBFGS{} (crosses)
    and the \FD{} root search (filled circles).
    The errors are shown as functions of the continued-fraction truncation
    depth $N$ at \bh{} charge $Q=0.499995$.
    The displayed truncation depths are
    $N\in\{900,2000,3000,4000,5000,6000\}$.
    Each method uses its own reference frequency $\omega_{N,\max}$
    at $N_{\max}=12000$.
    }
    \label{fig:truncation_error_Q_0p499995_far_omega}
\end{figure*}

We compare the truncation-depth convergence of \LBFGS{} with that of the conventional \FD{} method near extremality.

Figure~\ref{fig:truncation_error_Q_0p499995_far_omega} shows the relative errors
in the real and imaginary parts of the frequency at \bh{} charge $Q=0.499995$.
At each truncation depth $N$, we compute the real-part relative error using
Eq.~\eqref{eq:error_rel_real}. For the imaginary-part relative error, we
replace $\Real$ with $\Imag$ in the same equation.
Each pipeline uses its own reference frequency $\omega_{N,\max}$
at $N_{\max}=12000$. Both \LBFGS{} (crosses) and the \FD{} root search (filled circles)
converge rapidly as $N$ increases.
At $N=6000$, the real-part relative errors (Figure~\ref{fig:truncation_error_Q_0p499995_far_omega}, left)
are below $10^{-9}$ and $10^{-8}$ for \LBFGS{} and \FD{}, respectively.
The imaginary-part relative errors (Figure~\ref{fig:truncation_error_Q_0p499995_far_omega}, right)
are of order $10^{-7}$ for both methods. These results show comparable convergence toward the respective
$N_{\max}=12000$ references, with slightly smaller \LBFGS{} differences at
$N=6000$.

\begin{figure}
    \centering
\includegraphics[width=0.99\columnwidth]{\submissiondir 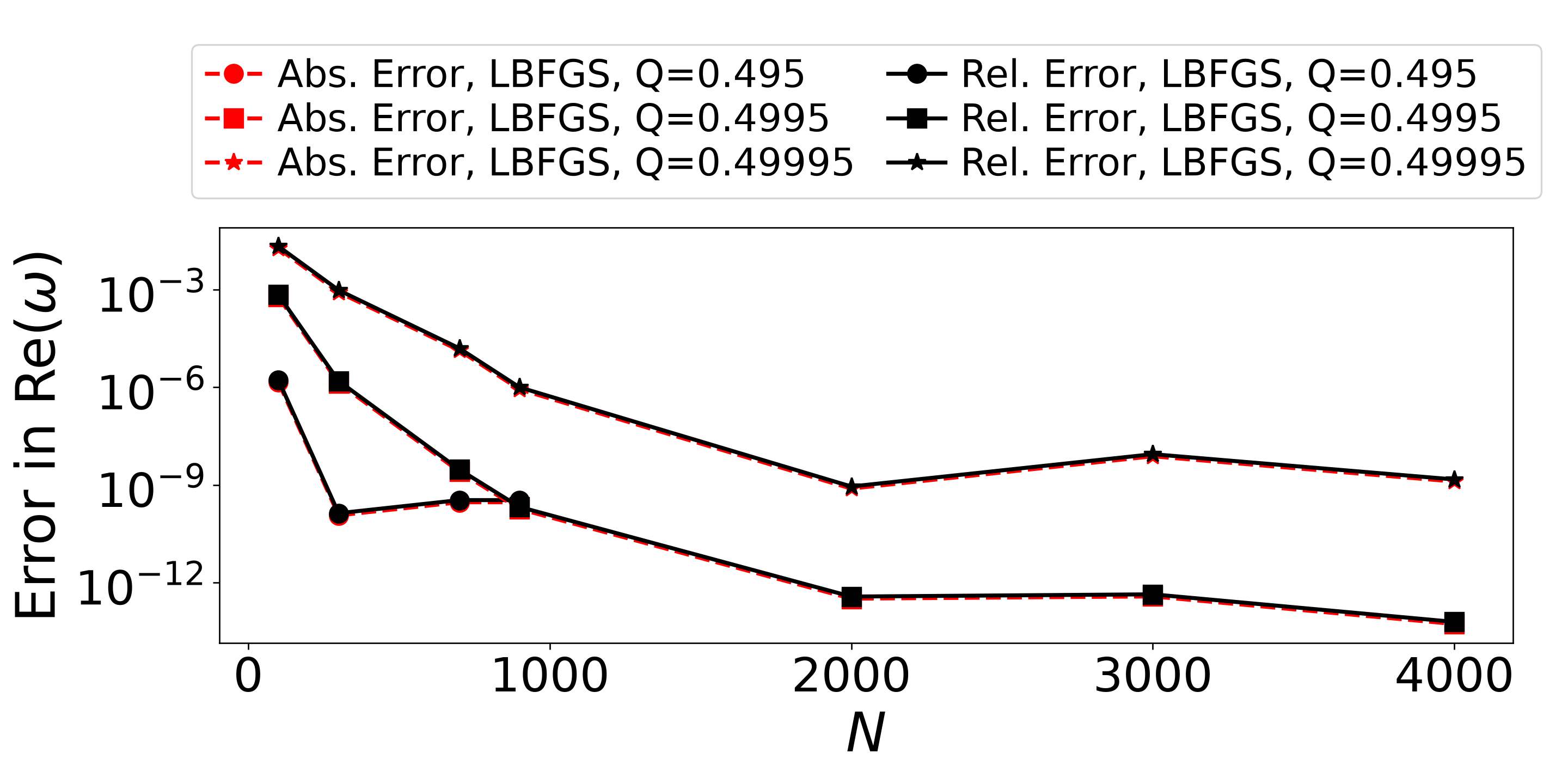}

    \vspace{0.3cm}

    \includegraphics[width=0.99\columnwidth]{\submissiondir 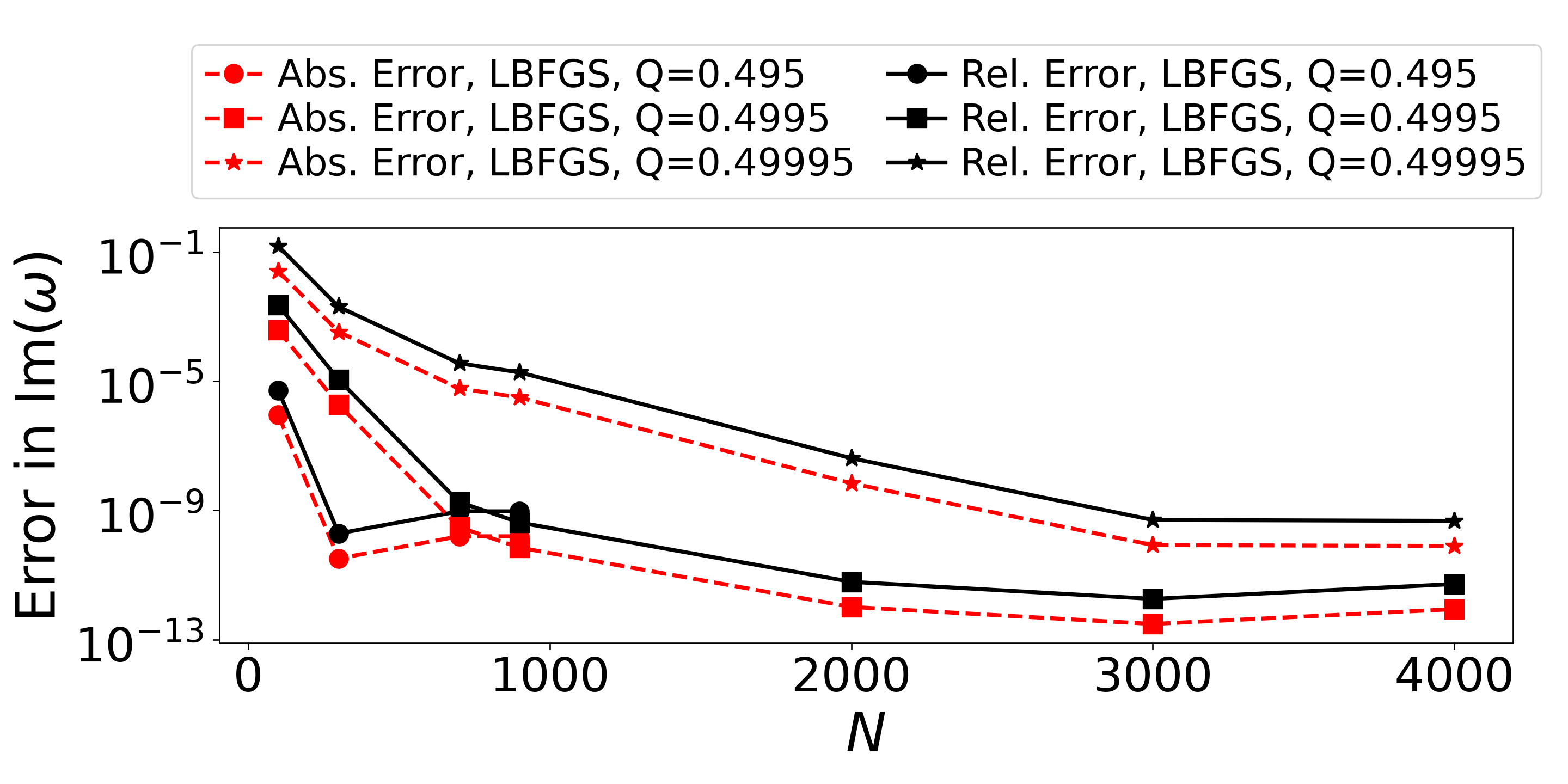}

    \caption{
    Absolute (red dashed curves) and relative (black solid curves) errors
    (Eqs.~\eqref{eq:error_abs_real} and~\eqref{eq:error_rel_real},
    respectively, applied to each frequency component) in the real part
    $\Real(\omega)$ (top) and imaginary part $\Imag(\omega)$ (bottom) as
    functions of the continued-fraction truncation depth $N$. Results are
    shown for the near-extremal \bh{} charges $Q=0.495$ (circles),
    $0.4995$ (squares), and $0.49995$ (stars), using the \LBFGS{} optimizer.
    Errors are evaluated relative to the reference frequency $\omega_{N,\max}$
    at the same charge and $N_{\max}=12000$.
    }

    \label{fig:error_convergence_lbfgs_multiQ_omega}
\end{figure}

We now examine the \LBFGS{} behavior as the \bh{} charge approaches extremality. Figure~\ref{fig:error_convergence_lbfgs_multiQ_omega} shows the absolute and relative truncation-depth convergence errors computed using \LBFGS{} on a logarithmic scale as functions of the truncation depth $N$ for the \bh{} charges $Q=0.495$, $0.4995$, and $0.49995$. The errors generally decrease as $N$ increases, with the fastest convergence observed for the \bh{} charge $Q=0.495$. For $Q=0.495$, points with zero difference are omitted.\textsuperscript{\ref{fn:zero_log_error}} At all three charges, the \LBFGS{} frequencies approach their
respective $N_{\max}=12000$ references as the truncation depth $N$
increases. As expected, a larger $N$ is generally needed to reach
comparable agreement closer to extremality.

\subsection{Sensitivity to Initial Conditions}
\label{subsec:initial_condition_sensitivity}

To illustrate the sensitivity of each numerical method to the initial guess,
we construct an example basin of attraction. The basin of attraction of a
root is the set of initial guesses from which a method converges to that
root. We estimate these basins by starting each method from every point of
a uniform $18\times21$ grid of initial guesses in the complex
initial-frequency plane and recording where each run ends.

The same grid is used for three numerical pipelines summarized in
Table~\ref{tab:qnm_methods}: one \AD{}-based pipeline and two \FD{}-based
pipelines. We use \AD{}~\LBFGS{} and the \FD{} root search with SciPy's Powell hybrid
(HYBR) root finder, both described in Sec.~\ref{subsec:ad_optimizer_comparison}.
The third pipeline is \FD{}--\BFGS{}. For these basin calculations, the two
\FD{} pipelines use their respective default \FD{} step-selection rules
in SciPy 1.15.0. As described in Appendix~\ref{app:sub:LBFGS},
\FD{}--\BFGS{} combines a three-point centered \FD{} gradient with a \BFGS{}
optimizer. We include this second quasi-Newton pipeline to illustrate how sensitivity
to the initial guess can vary between methods in the same optimizer family. Note that this remains an end-to-end pipeline
comparison rather than a strict isolation of the derivative method.

For each \bh{} charge $Q$, we select the continued-fraction
truncation depth $N$ using convergence tests similar to those
shown in Figure~\ref{fig:error_convergence_lbfgs_multiQ_omega}.
We use the same value of $N$ for all initial guesses and all
three methods listed in Table~\ref{tab:qnm_methods}.

\begin{table*}[t]
    \centering
    \caption{
Numerical pipelines used in the comparison of basins of attraction in
Sec.~\ref{subsec:initial_condition_sensitivity}.
Section~\ref{sec:applications:RN:BH} defines Leaver's truncated continued
fraction $J_N(\omega)$ in Eq.~\eqref{eq:gen_continued_frac}.
The basins shown in Figure~\ref{fig:initial_condition_basins}
are computed at \bh{} charge $Q=0.499995$ and truncation depth $N=8000$.
    }
    \label{tab:qnm_methods}

    \begin{tabular}{llll}
        \toprule
        Method
        & Mathematical task
        & Implementation
        & Numerical algorithm \\
        \midrule

        \FD{}
        & Solve $\Real J_N(\omega)=\Imag J_N(\omega)=0$
        & SciPy
        & Powell hybrid (HYBR) \\

        \FD{}--\BFGS{}
        & Minimize $\mathcal{L}_N(\omega)=|J_N(\omega)|$
        & SciPy
        & Full-memory \BFGS{} \\

        \AD{}~\LBFGS{}
        & Minimize $\mathcal{L}_N(\omega)=|J_N(\omega)|$
        & PyTorch
        & Limited-memory \BFGS{} \\

        \bottomrule
    \end{tabular}
\end{table*}

\begin{figure}[t]
    \centering
    \includegraphics[width=\linewidth]{\submissiondir 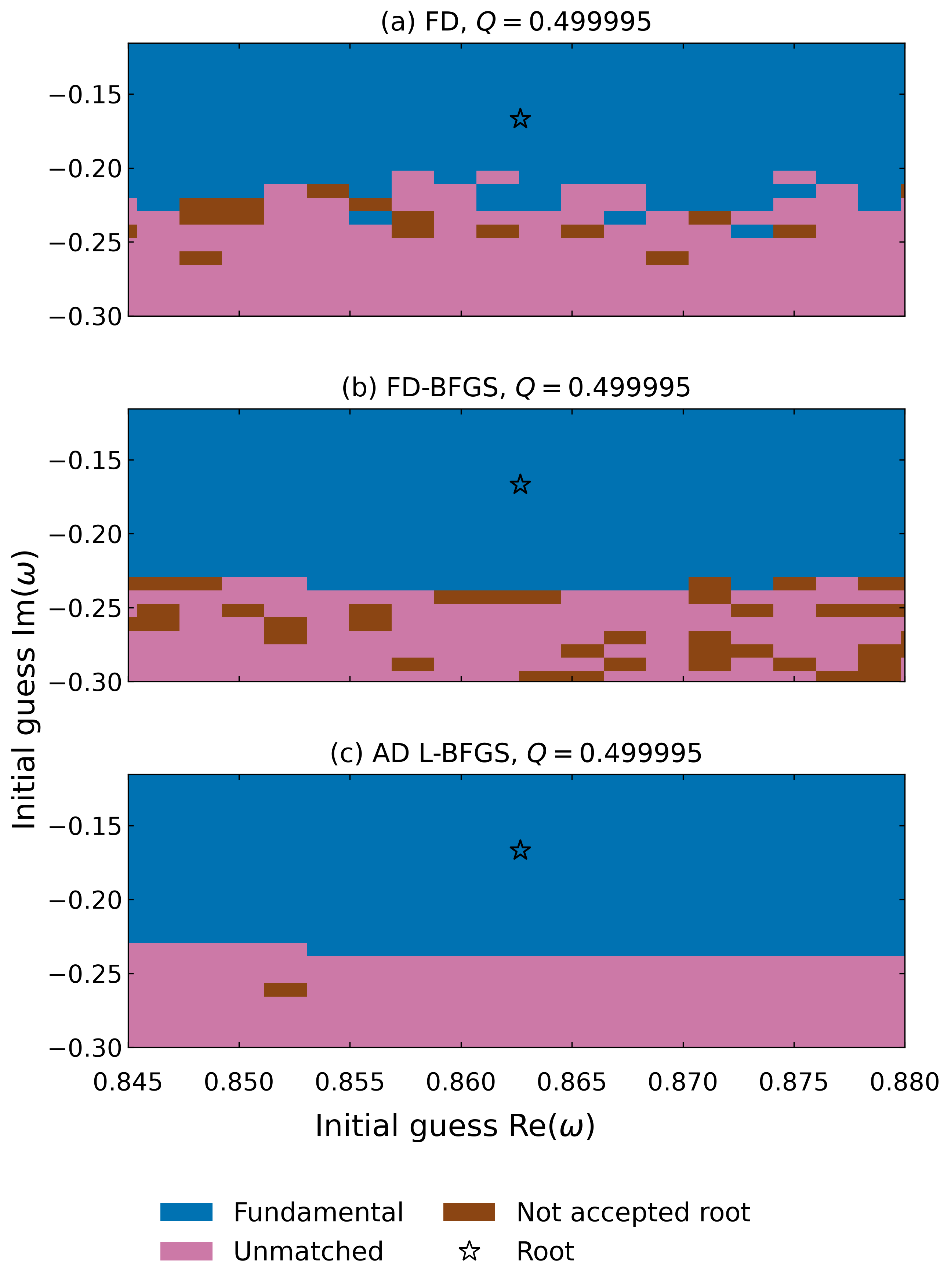}
    \caption{
    Basins of attraction for the initial frequency guesses at \bh{} charge $Q=0.499995$
    for (a) \FD{}, (b) \FD{}--\BFGS{}, and (c) \AD{}~\LBFGS{}, all computed at $N=8000$, angular multipole index $\ell=2$, and gravitational sector $i=2$. Blue denotes a residual-accepted terminal endpoint uniquely within
    an absolute complex-frequency distance of $10^{-6}$ from that method's own
    $N_{\max}=15000$ fundamental-mode reference (or its symmetry partner).
    Pink denotes a residual-accepted endpoint not matched to the selected
    fundamental reference.
    Brown denotes a terminal result that does not pass the strict
    analysis residual criterion $\mathcal{L}_N(\omega)<10^{-9}$.
    Stars mark the method-specific fundamental references.
    }
    \label{fig:initial_condition_basins}
\end{figure}

Figure~\ref{fig:initial_condition_basins} shows the initial-condition basins at \bh{} charge $Q=0.499995$. The star marks the fundamental frequency $\omega_{N,\max}$ with positive real part,
computed with the same pipeline at $N_{\max}=15000$.
Blue cells denote initial guesses that converge to the
fundamental frequency $z_+=\omega_{N,\max}$ or to its
symmetry partner $z_-=-\overline{\omega_{N,\max}}$.
To assign a terminal frequency $\omega$ to the fundamental basin,
we require the absolute loss $\mathcal{L}_N(\omega)=|J_N(\omega)|$
defined in Eq.~\eqref{eq:rn_absolute_loss} to be below $10^{-9}$. We also require $|\omega-z|<10^{-6}$ for exactly one
$z\in\{z_+,z_-\}$. Here $|\omega-z|$ is the Euclidean distance between the terminal frequency
$\omega$ and a target frequency $z$ in the complex
frequency plane and is given by
\begin{equation}
\label{eq:basin_frequency_distance}
|\omega-z| =
\sqrt{\bigl[\Real(\omega)-\Real(z)\bigr]^2
     +\bigl[\Imag(\omega)-\Imag(z)\bigr]^2}.
\end{equation}
Pink cells satisfy the residual criterion but not the fundamental-root matching criterion, consistent with convergence to overtones. Brown cells indicate $\mathcal{L}_N(\omega)\geq10^{-9}$.

To quantify numerical robustness, we define the residual-acceptance
fraction
\begin{equation}
    \label{eq:basin_success_fraction}
    p_{\rm success}
    =
    \frac{N_{\rm successful}}{N_{\rm attempted}}.
\end{equation}

Here, $N_{\rm attempted}$ is the total number of initial guesses tested
with each pipeline. $N_{\rm successful}$ counts finite terminal endpoints satisfying
$\mathcal{L}_N(\omega)<10^{-9}$, irrespective of whether they
match the selected fundamental reference. Thus, $p_{\rm success}$ measures
residual acceptance, not convergence to the fundamental mode.

We also report the fundamental-mode matching fraction
\begin{equation}
    \label{eq:basin_fundamental_fraction}
    p_{\rm fund}
    =
    \frac{N_{\rm fundamental}}{N_{\rm attempted}}.
\end{equation}
Here, $N_{\rm fundamental}$ counts residual-accepted endpoints
within $10^{-6}$ of the corresponding pipeline's fundamental
reference or its symmetry partner, represented by blue cells in
Figure~\ref{fig:initial_condition_basins}.

Residual-accepted endpoints that do not match the fundamental
reference contribute to $p_{\rm success}$ but not to $p_{\rm fund}$;
they may correspond to other modes.
Both fractions depend on the sampled initial-guess window.
Table~\ref{tab:basin_success_focused} reports both fractions.

\begin{table}
    \centering
    \caption{
    Residual-acceptance fraction $p_{\rm success}$ (Eq.~\eqref{eq:basin_success_fraction})
    and fundamental-mode matching fraction $p_{\rm fund}$
    (Eq.~\eqref{eq:basin_fundamental_fraction}) for the basin comparison in
    Sec.~\ref{subsec:initial_condition_sensitivity}. Both fractions use all
    378 initial guesses in Figure~\ref{fig:initial_condition_basins} at
    \bh{} charge $Q=0.499995$ as their denominator.
    }
    \label{tab:basin_success_focused}
    \begin{tabular}{lccc}
        \hline\hline
        Method & $N_{\rm successful}/N_{\rm attempted}$
               & $p_{\rm success}$ & $p_{\rm fund}$ \\
        \hline
        \FD{}          & $364/378$ & $0.9630$ & $0.5714$ \\
        \FD{}--\BFGS{}    & $344/378$ & $0.9101$ & $0.6455$ \\
        \AD{}~\LBFGS{}  & $377/378$ & $0.9974$ & $0.6561$ \\
        \hline\hline
    \end{tabular}
\end{table}

For the parameters considered, Figure~\ref{fig:initial_condition_basins} shows that \AD{}~\LBFGS{} produces a large, connected basin of attraction for the fundamental mode, separated from the unmatched-root region by a nearly uniform basin boundary. The \FD{} and \FD{}--\BFGS{} basins exhibit more irregular boundaries and more nonaccepted points, with \FD{}--\BFGS{} giving the lowest residual-acceptance fraction. Consistently, Table~\ref{tab:basin_success_focused} shows that \AD{}~\LBFGS{} achieves the largest acceptance fraction, $p_{\rm success}=0.9974$.

We also examine the sensitivity to the initial frequency guess
in the Schwarzschild limit ($Q=0$), using a truncation depth
$N=2000$ (not shown in Figure~\ref{fig:initial_condition_basins}).
For all three pipelines, nearly all sampled initial guesses
converge to the fundamental mode. For this uncharged case,
\AD{}~\LBFGS{} shows no clear advantage over the two \FD{}
pipelines. Its reduced sensitivity to the initial guess
becomes more apparent in the more challenging near-extremal
regime in the charged case.

\section{Summary and Conclusions}
\label{sec:summary_conclusions}

We combined Leaver's continued-fraction method with \AD{} to compute the \QNM{} frequencies of \RN{} \bh{s}. We formulated the frequency search as a minimization problem using a loss function
constructed from the truncated continued fraction. For the
AD-based searches, we tested the optimizers \LBFGS{}, \AdamW{}, and gradient
descent with Nesterov momentum. \AD{} supplied the required gradients without an \FD{} step. We assessed accuracy, truncation-depth convergence, and sensitivity to initial guesses, with particular attention to the near-extremal regime. The convergence and basin comparisons focus on complete numerical
pipelines and do not isolate the effect of \AD{}.
The main results are:

\begin{itemize}

\item Our implementation reproduces Leaver's \cite{Leaver:1990zz} frequencies to the
reported digits for most configurations. The largest discrepancy occurs
for the near-extremal electromagnetic dipole.

\item For the gravitational-led quadrupole on the damped branch, the
oscillation frequency increases and the decay rate decreases as the
\bh{} charge increases across the sampled near-extremal values.
\LBFGS{} tracks this branch without observed numerical failures
or root switching.


\item In the timing benchmark, the \FD{} root search had the shortest
runtimes. Among the \AD{} pipelines, \LBFGS{} and \AdamW{} had
comparable runtimes and were generally faster than \SGD{} at the sampled
truncation depths. This ranking can change with the optimizer
parameters, stopping criteria, and computing platform.

\item In the near-extremal comparison, \LBFGS{} and the \FD{}
root search show comparable convergence toward their respective
reference frequencies. Incorporating \AD{} therefore does not remove
the need for higher truncation depths as the \bh{} charge
approaches extremality.

\item For the sampled near-extremal initial frequencies, \AD{}~\LBFGS{} produces a
large, connected fundamental-mode basin. It has both the highest
residual-acceptance fraction and the highest fundamental-mode matching
fraction of the three pipelines. \FD{}--\BFGS{} has the lowest
residual-acceptance fraction.

\item At \bh{} charge $Q=0$, all initial guesses for all pipelines were
successful. For \LBFGS{}, six frequencies converged to the first
overtone and all the rest to the fundamental frequency.
The observed advantage of \LBFGS{} in
initial-guess robustness is therefore most evident in the tested
near-extremal regime. 

\end{itemize}

We plan to extend our method to high-spin Kerr \bh{s}, particularly in the near-extremal regime~\cite{Yang:2013uba,Saha:2025nsg}. \AD{} could also be coupled to other methods for computing \QNM{} frequencies beyond Leaver's method. Additional minimizers, including Levenberg--Marquardt, could be explored using frameworks beyond PyTorch, such as TensorFlow~\cite{abadi2016tensorflow}.
We also plan to extend the PyTorch implementation to evaluate the loss function and its gradient on GPUs.
The convergence of the continued fraction can be improved by
approximating the remainder of the infinite fraction beyond the
truncation index, known as the ``rest,'' and using it to initialize
the downward evaluation~\cite{Nollert:1993zz,Berti:2003zu}.
Combining this approach with \AD{} is left for future work.

\section{Acknowledgments}

This paper is dedicated to the memory of A.~Griewank, whose enormous contributions to the field of \AD{} inspired this paper. We thank E.~Han and E.~Kopteva
for useful discussions and H.~Witek for her valuable comments.
We also thank H.~O.~Silva and A.~K.-W.~Chung for pointing us to useful references.
D.~N.~Garzon acknowledges support from the AAUW Doctoral Fellowship and the Illinois Center for Advanced Studies of the Universe (ICASU) Graduate Fellowship at the University of Illinois Urbana-Champaign. D.~Tallana acknowledges support from the Department of Mathematics and the Graduate School Fellowship at the University of Colorado Boulder.
This work used
Expanse at the San Diego Supercomputer Center
through allocation
PHY240323
from the Advanced Cyberinfrastructure Coordination Ecosystem: Services and Support (ACCESS) program, which is supported by U.S. National Science Foundation grants Nos.~2138259, 2138286, 2138307, 2137603, and 2138296.
Calculations were performed using Mathematica~\cite{mathematica14},
together with PyTorch~\cite{Paszke:2019xhz},
NumPy~\cite{harris2020array}, and SciPy~\cite{2020SciPy-NMeth}. 

\appendix

\bibliography{\submissiondir main}

\begin{thebibliography}{50}%
\makeatletter
\providecommand \@ifxundefined [1]{%
 \@ifx{#1\undefined}
}%
\providecommand \@ifnum [1]{%
 \ifnum #1\expandafter \@firstoftwo
 \else \expandafter \@secondoftwo
 \fi
}%
\providecommand \@ifx [1]{%
 \ifx #1\expandafter \@firstoftwo
 \else \expandafter \@secondoftwo
 \fi
}%
\providecommand \natexlab [1]{#1}%
\providecommand \enquote  [1]{``#1''}%
\providecommand \bibnamefont  [1]{#1}%
\providecommand \bibfnamefont [1]{#1}%
\providecommand \citenamefont [1]{#1}%
\providecommand \href@noop [0]{\@secondoftwo}%
\providecommand \href [0]{\begingroup \@sanitize@url \@href}%
\providecommand \@href[1]{\@@startlink{#1}\@@href}%
\providecommand \@@href[1]{\endgroup#1\@@endlink}%
\providecommand \@sanitize@url [0]{\catcode `\\12\catcode `\$12\catcode
  `\&12\catcode `\#12\catcode `\^12\catcode `\_12\catcode `\%12\relax}%
\providecommand \@@startlink[1]{}%
\providecommand \@@endlink[0]{}%
\providecommand \url  [0]{\begingroup\@sanitize@url \@url }%
\providecommand \@url [1]{\endgroup\@href {#1}{\urlprefix }}%
\providecommand \urlprefix  [0]{URL }%
\providecommand \Eprint [0]{\href }%
\providecommand \doibase [0]{https://doi.org/}%
\providecommand \selectlanguage [0]{\@gobble}%
\providecommand \bibinfo  [0]{\@secondoftwo}%
\providecommand \bibfield  [0]{\@secondoftwo}%
\providecommand \translation [1]{[#1]}%
\providecommand \BibitemOpen [0]{}%
\providecommand \bibitemStop [0]{}%
\providecommand \bibitemNoStop [0]{.\EOS\space}%
\providecommand \EOS [0]{\spacefactor3000\relax}%
\providecommand \BibitemShut  [1]{\csname bibitem#1\endcsname}%
\let\auto@bib@innerbib\@empty
\bibitem [{\citenamefont {Abac}\ \emph
  {et~al.}(2026{\natexlab{a}})\citenamefont {Abac} \emph
  {et~al.}}]{LIGOScientific:2026wfs}%
  \BibitemOpen
  \bibfield  {author} {\bibinfo {author} {\bibfnamefont {A.~G.}\ \bibnamefont
  {Abac}} \emph {et~al.} (\bibinfo {collaboration} {LIGO Scientific, VIRGO,
  KAGRA}),\ }\href@noop {} {\bibinfo {title} {{GWTC-5.0: Observations from the
  Second Part of the Fourth LIGO-Virgo-KAGRA Observing Run and Updates to the
  Gravitational-Wave Transient Catalog}}} (\bibinfo {year}
  {2026}{\natexlab{a}}),\ \Eprint {https://arxiv.org/abs/2605.27225}
  {arXiv:2605.27225 [gr-qc]} \BibitemShut {NoStop}%
\bibitem [{\citenamefont {Abac}\ \emph
  {et~al.}(2026{\natexlab{b}})\citenamefont {Abac} \emph
  {et~al.}}]{LIGOScientific:2025slb}%
  \BibitemOpen
  \bibfield  {author} {\bibinfo {author} {\bibfnamefont {A.~G.}\ \bibnamefont
  {Abac}} \emph {et~al.} (\bibinfo {collaboration} {LIGO Scientific, VIRGO,
  KAGRA}),\ }\bibfield  {title} {\bibinfo {title} {{GWTC-4.0: Updating the
  Gravitational-Wave Transient Catalog with Observations from the First Part of
  the Fourth LIGO-Virgo-KAGRA Observing Run}},\ }\href
  {https://doi.org/10.3847/2041-8213/ae2c74} {\bibfield  {journal} {\bibinfo
  {journal} {Astrophys. J. Lett.}\ }\textbf {\bibinfo {volume} {1004}},\
  \bibinfo {pages} {L22} (\bibinfo {year} {2026}{\natexlab{b}})},\ \Eprint
  {https://arxiv.org/abs/2508.18082} {arXiv:2508.18082 [gr-qc]} \BibitemShut
  {NoStop}%
\bibitem [{\citenamefont {Abbott}\ \emph
  {et~al.}(2023{\natexlab{a}})\citenamefont {Abbott} \emph
  {et~al.}}]{KAGRA:2021vkt}%
  \BibitemOpen
  \bibfield  {author} {\bibinfo {author} {\bibfnamefont {R.}~\bibnamefont
  {Abbott}} \emph {et~al.} (\bibinfo {collaboration} {KAGRA, VIRGO, LIGO
  Scientific}),\ }\bibfield  {title} {\bibinfo {title} {{GWTC-3: Compact Binary
  Coalescences Observed by LIGO and Virgo during the Second Part of the Third
  Observing Run}},\ }\href {https://doi.org/10.1103/PhysRevX.13.041039}
  {\bibfield  {journal} {\bibinfo  {journal} {Phys. Rev. X}\ }\textbf {\bibinfo
  {volume} {13}},\ \bibinfo {pages} {041039} (\bibinfo {year}
  {2023}{\natexlab{a}})},\ \Eprint {https://arxiv.org/abs/2111.03606}
  {arXiv:2111.03606 [gr-qc]} \BibitemShut {NoStop}%
\bibitem [{\citenamefont {Abbott}\ \emph
  {et~al.}(2016{\natexlab{a}})\citenamefont {Abbott} \emph
  {et~al.}}]{LIGOScientific:2016aoc}%
  \BibitemOpen
  \bibfield  {author} {\bibinfo {author} {\bibfnamefont {B.~P.}\ \bibnamefont
  {Abbott}} \emph {et~al.} (\bibinfo {collaboration} {LIGO Scientific,
  Virgo}),\ }\bibfield  {title} {\bibinfo {title} {{Observation of
  Gravitational Waves from a Binary Black Hole Merger}},\ }\href
  {https://doi.org/10.1103/PhysRevLett.116.061102} {\bibfield  {journal}
  {\bibinfo  {journal} {Phys. Rev. Lett.}\ }\textbf {\bibinfo {volume} {116}},\
  \bibinfo {pages} {061102} (\bibinfo {year} {2016}{\natexlab{a}})},\ \Eprint
  {https://arxiv.org/abs/1602.03837} {arXiv:1602.03837 [gr-qc]} \BibitemShut
  {NoStop}%
\bibitem [{\citenamefont {Abbott}\ \emph {et~al.}(2025)\citenamefont {Abbott}
  \emph {et~al.}}]{LIGOScientific:2021sio}%
  \BibitemOpen
  \bibfield  {author} {\bibinfo {author} {\bibfnamefont {R.}~\bibnamefont
  {Abbott}} \emph {et~al.} (\bibinfo {collaboration} {LIGO Scientific, VIRGO,
  KAGRA}),\ }\bibfield  {title} {\bibinfo {title} {{Tests of General Relativity
  with GWTC-3}},\ }\href {https://doi.org/10.1103/PhysRevD.112.084080}
  {\bibfield  {journal} {\bibinfo  {journal} {Phys. Rev. D}\ }\textbf {\bibinfo
  {volume} {112}},\ \bibinfo {pages} {084080} (\bibinfo {year} {2025})},\
  \Eprint {https://arxiv.org/abs/2112.06861} {arXiv:2112.06861 [gr-qc]}
  \BibitemShut {NoStop}%
\bibitem [{\citenamefont {Abac}\ \emph
  {et~al.}(2026{\natexlab{c}})\citenamefont {Abac} \emph
  {et~al.}}]{LIGOScientific:2025wao}%
  \BibitemOpen
  \bibfield  {author} {\bibinfo {author} {\bibfnamefont {A.~G.}\ \bibnamefont
  {Abac}} \emph {et~al.} (\bibinfo {collaboration} {LIGO Scientific, Virgo,
  KAGRA}),\ }\bibfield  {title} {\bibinfo {title} {{Black Hole Spectroscopy and
  Tests of General Relativity with GW250114}},\ }\href
  {https://doi.org/10.1103/6c61-fm1n} {\bibfield  {journal} {\bibinfo
  {journal} {Phys. Rev. Lett.}\ }\textbf {\bibinfo {volume} {136}},\ \bibinfo
  {pages} {041403} (\bibinfo {year} {2026}{\natexlab{c}})},\ \Eprint
  {https://arxiv.org/abs/2509.08099} {arXiv:2509.08099 [gr-qc]} \BibitemShut
  {NoStop}%
\bibitem [{\citenamefont {Abac}\ \emph
  {et~al.}(2026{\natexlab{d}})\citenamefont {Abac} \emph
  {et~al.}}]{LIGOScientific:2026oim}%
  \BibitemOpen
  \bibfield  {author} {\bibinfo {author} {\bibfnamefont {A.~G.}\ \bibnamefont
  {Abac}} \emph {et~al.} (\bibinfo {collaboration} {LIGO Scientific, VIRGO,
  KAGRA}),\ }\href@noop {} {\bibinfo {title} {{GWTC-5.0: Tests of General
  Relativity}}} (\bibinfo {year} {2026}{\natexlab{d}}),\ \Eprint
  {https://arxiv.org/abs/2607.19293} {arXiv:2607.19293 [gr-qc]} \BibitemShut
  {NoStop}%
\bibitem [{\citenamefont {Abbott}\ \emph
  {et~al.}(2016{\natexlab{b}})\citenamefont {Abbott} \emph
  {et~al.}}]{LIGOScientific:2016lio}%
  \BibitemOpen
  \bibfield  {author} {\bibinfo {author} {\bibfnamefont {B.~P.}\ \bibnamefont
  {Abbott}} \emph {et~al.} (\bibinfo {collaboration} {LIGO Scientific,
  Virgo}),\ }\bibfield  {title} {\bibinfo {title} {{Tests of general relativity
  with GW150914}},\ }\href {https://doi.org/10.1103/PhysRevLett.116.221101}
  {\bibfield  {journal} {\bibinfo  {journal} {Phys. Rev. Lett.}\ }\textbf
  {\bibinfo {volume} {116}},\ \bibinfo {pages} {221101} (\bibinfo {year}
  {2016}{\natexlab{b}})},\ \bibinfo {note} {[Erratum: Phys.Rev.Lett. 121,
  129902 (2018)]},\ \Eprint {https://arxiv.org/abs/1602.03841}
  {arXiv:1602.03841 [gr-qc]} \BibitemShut {NoStop}%
\bibitem [{\citenamefont {Krishnendu}\ and\ \citenamefont
  {Ohme}(2021)}]{Krishnendu:2021fga}%
  \BibitemOpen
  \bibfield  {author} {\bibinfo {author} {\bibfnamefont {N.~V.}\ \bibnamefont
  {Krishnendu}}\ and\ \bibinfo {author} {\bibfnamefont {F.}~\bibnamefont
  {Ohme}},\ }\bibfield  {title} {\bibinfo {title} {{Testing General Relativity
  with Gravitational Waves: An Overview}},\ }\href
  {https://doi.org/10.3390/universe7120497} {\bibfield  {journal} {\bibinfo
  {journal} {Universe}\ }\textbf {\bibinfo {volume} {7}},\ \bibinfo {pages}
  {497} (\bibinfo {year} {2021})},\ \Eprint {https://arxiv.org/abs/2201.05418}
  {arXiv:2201.05418 [gr-qc]} \BibitemShut {NoStop}%
\bibitem [{\citenamefont {Abbott}\ \emph
  {et~al.}(2023{\natexlab{b}})\citenamefont {Abbott} \emph
  {et~al.}}]{LIGOScientific:2021aug}%
  \BibitemOpen
  \bibfield  {author} {\bibinfo {author} {\bibfnamefont {R.}~\bibnamefont
  {Abbott}} \emph {et~al.} (\bibinfo {collaboration} {LIGO Scientific, Virgo,
  KAGRA}),\ }\bibfield  {title} {\bibinfo {title} {{Constraints on the Cosmic
  Expansion History from GWTC{\textendash}3}},\ }\href
  {https://doi.org/10.3847/1538-4357/ac74bb} {\bibfield  {journal} {\bibinfo
  {journal} {Astrophys. J.}\ }\textbf {\bibinfo {volume} {949}},\ \bibinfo
  {pages} {76} (\bibinfo {year} {2023}{\natexlab{b}})},\ \Eprint
  {https://arxiv.org/abs/2111.03604} {arXiv:2111.03604 [astro-ph.CO]}
  \BibitemShut {NoStop}%
\bibitem [{\citenamefont {Abac}\ \emph
  {et~al.}(2026{\natexlab{e}})\citenamefont {Abac} \emph
  {et~al.}}]{LIGOScientific:2025csr}%
  \BibitemOpen
  \bibfield  {author} {\bibinfo {author} {\bibfnamefont {A.~G.}\ \bibnamefont
  {Abac}} \emph {et~al.} (\bibinfo {collaboration} {LIGO Scientific, VIRGO,
  KAGRA}),\ }\bibfield  {title} {\bibinfo {title} {{Directed searches for
  gravitational waves from ultralight vector boson clouds around merger remnant
  and galactic black holes during the first part of the fourth LIGO-Virgo-KAGRA
  observing run}},\ }\href {https://doi.org/10.1103/mjfs-m6t7} {\bibfield
  {journal} {\bibinfo  {journal} {Phys. Rev. D}\ }\textbf {\bibinfo {volume}
  {114}},\ \bibinfo {pages} {022006} (\bibinfo {year} {2026}{\natexlab{e}})},\
  \Eprint {https://arxiv.org/abs/2509.07352} {arXiv:2509.07352 [gr-qc]}
  \BibitemShut {NoStop}%
\bibitem [{\citenamefont {Abbott}\ \emph {et~al.}(2017)\citenamefont {Abbott}
  \emph {et~al.}}]{LIGOScientific:2017zic}%
  \BibitemOpen
  \bibfield  {author} {\bibinfo {author} {\bibfnamefont {B.~P.}\ \bibnamefont
  {Abbott}} \emph {et~al.} (\bibinfo {collaboration} {LIGO Scientific, Virgo,
  Fermi-GBM, INTEGRAL}),\ }\bibfield  {title} {\bibinfo {title} {{Gravitational
  Waves and Gamma-rays from a Binary Neutron Star Merger: GW170817 and GRB
  170817A}},\ }\href {https://doi.org/10.3847/2041-8213/aa920c} {\bibfield
  {journal} {\bibinfo  {journal} {Astrophys. J. Lett.}\ }\textbf {\bibinfo
  {volume} {848}},\ \bibinfo {pages} {L13} (\bibinfo {year} {2017})},\ \Eprint
  {https://arxiv.org/abs/1710.05834} {arXiv:1710.05834 [astro-ph.HE]}
  \BibitemShut {NoStop}%
\bibitem [{\citenamefont {Leaver}(1990)}]{Leaver:1990zz}%
  \BibitemOpen
  \bibfield  {author} {\bibinfo {author} {\bibfnamefont {E.~W.}\ \bibnamefont
  {Leaver}},\ }\bibfield  {title} {\bibinfo {title} {{Quasinormal modes of
  Reissner-Nordstr{\"o}m black holes}},\ }\href
  {https://doi.org/10.1103/PhysRevD.41.2986} {\bibfield  {journal} {\bibinfo
  {journal} {Phys. Rev. D}\ }\textbf {\bibinfo {volume} {41}},\ \bibinfo
  {pages} {2986} (\bibinfo {year} {1990})}\BibitemShut {NoStop}%
\bibitem [{\citenamefont {Richartz}\ and\ \citenamefont
  {Giugno}(2014)}]{Richartz:2014jla}%
  \BibitemOpen
  \bibfield  {author} {\bibinfo {author} {\bibfnamefont {M.}~\bibnamefont
  {Richartz}}\ and\ \bibinfo {author} {\bibfnamefont {D.}~\bibnamefont
  {Giugno}},\ }\bibfield  {title} {\bibinfo {title} {{Quasinormal modes of
  charged fields around a Reissner-Nordstr{\"o}m black hole}},\ }\href
  {https://doi.org/10.1103/PhysRevD.90.124011} {\bibfield  {journal} {\bibinfo
  {journal} {Phys. Rev. D}\ }\textbf {\bibinfo {volume} {90}},\ \bibinfo
  {pages} {124011} (\bibinfo {year} {2014})},\ \Eprint
  {https://arxiv.org/abs/1409.7440} {arXiv:1409.7440 [gr-qc]} \BibitemShut
  {NoStop}%
\bibitem [{\citenamefont {Yang}\ \emph {et~al.}(2013)\citenamefont {Yang},
  \citenamefont {Zimmerman}, \citenamefont {Zengino{\u{g}}lu}, \citenamefont
  {Zhang}, \citenamefont {Berti},\ and\ \citenamefont {Chen}}]{Yang:2013uba}%
  \BibitemOpen
  \bibfield  {author} {\bibinfo {author} {\bibfnamefont {H.}~\bibnamefont
  {Yang}}, \bibinfo {author} {\bibfnamefont {A.}~\bibnamefont {Zimmerman}},
  \bibinfo {author} {\bibfnamefont {A.}~\bibnamefont {Zengino{\u{g}}lu}},
  \bibinfo {author} {\bibfnamefont {F.}~\bibnamefont {Zhang}}, \bibinfo
  {author} {\bibfnamefont {E.}~\bibnamefont {Berti}},\ and\ \bibinfo {author}
  {\bibfnamefont {Y.}~\bibnamefont {Chen}},\ }\bibfield  {title} {\bibinfo
  {title} {{Quasinormal modes of nearly extremal Kerr spacetimes: spectrum
  bifurcation and power-law ringdown}},\ }\href
  {https://doi.org/10.1103/PhysRevD.88.044047} {\bibfield  {journal} {\bibinfo
  {journal} {Phys. Rev. D}\ }\textbf {\bibinfo {volume} {88}},\ \bibinfo
  {pages} {044047} (\bibinfo {year} {2013})},\ \Eprint
  {https://arxiv.org/abs/1307.8086} {arXiv:1307.8086 [gr-qc]} \BibitemShut
  {NoStop}%
\bibitem [{\citenamefont {Cook}\ and\ \citenamefont
  {Zalutskiy}(2014)}]{Cook:2014cta}%
  \BibitemOpen
  \bibfield  {author} {\bibinfo {author} {\bibfnamefont {G.~B.}\ \bibnamefont
  {Cook}}\ and\ \bibinfo {author} {\bibfnamefont {M.}~\bibnamefont
  {Zalutskiy}},\ }\bibfield  {title} {\bibinfo {title} {{Gravitational
  perturbations of the Kerr geometry: High-accuracy study}},\ }\href
  {https://doi.org/10.1103/PhysRevD.90.124021} {\bibfield  {journal} {\bibinfo
  {journal} {Phys. Rev. D}\ }\textbf {\bibinfo {volume} {90}},\ \bibinfo
  {pages} {124021} (\bibinfo {year} {2014})},\ \Eprint
  {https://arxiv.org/abs/1410.7698} {arXiv:1410.7698 [gr-qc]} \BibitemShut
  {NoStop}%
\bibitem [{\citenamefont {Berti}\ \emph {et~al.}(2004)\citenamefont {Berti},
  \citenamefont {Cardoso},\ and\ \citenamefont {Yoshida}}]{Berti:2004um}%
  \BibitemOpen
  \bibfield  {author} {\bibinfo {author} {\bibfnamefont {E.}~\bibnamefont
  {Berti}}, \bibinfo {author} {\bibfnamefont {V.}~\bibnamefont {Cardoso}},\
  and\ \bibinfo {author} {\bibfnamefont {S.}~\bibnamefont {Yoshida}},\
  }\bibfield  {title} {\bibinfo {title} {{Highly damped quasinormal modes of
  Kerr black holes: A Complete numerical investigation}},\ }\href
  {https://doi.org/10.1103/PhysRevD.69.124018} {\bibfield  {journal} {\bibinfo
  {journal} {Phys. Rev. D}\ }\textbf {\bibinfo {volume} {69}},\ \bibinfo
  {pages} {124018} (\bibinfo {year} {2004})},\ \Eprint
  {https://arxiv.org/abs/gr-qc/0401052} {arXiv:gr-qc/0401052} \BibitemShut
  {NoStop}%
\bibitem [{\citenamefont {Saha}\ and\ \citenamefont
  {Silva}(2026)}]{Saha:2025nsg}%
  \BibitemOpen
  \bibfield  {author} {\bibinfo {author} {\bibfnamefont {S.}~\bibnamefont
  {Saha}}\ and\ \bibinfo {author} {\bibfnamefont {H.~O.}\ \bibnamefont
  {Silva}},\ }\bibfield  {title} {\bibinfo {title} {{Quasinormal modes of
  Kerr-Newman black holes: Revisiting the Dudley-Finley approximation}},\
  }\href {https://doi.org/10.1103/2wc1-yntl} {\bibfield  {journal} {\bibinfo
  {journal} {Phys. Rev. D}\ }\textbf {\bibinfo {volume} {113}},\ \bibinfo
  {pages} {064009} (\bibinfo {year} {2026})},\ \Eprint
  {https://arxiv.org/abs/2510.05354} {arXiv:2510.05354 [gr-qc]} \BibitemShut
  {NoStop}%
\bibitem [{\citenamefont {Leaver}(1985)}]{Leaver:1985ax}%
  \BibitemOpen
  \bibfield  {author} {\bibinfo {author} {\bibfnamefont {E.~W.}\ \bibnamefont
  {Leaver}},\ }\bibfield  {title} {\bibinfo {title} {{An analytic
  representation for the quasi-normal modes of Kerr black holes}},\ }\href
  {https://doi.org/10.1098/rspa.1985.0119} {\bibfield  {journal} {\bibinfo
  {journal} {Proc. Roy. Soc. Lond. A}\ }\textbf {\bibinfo {volume} {402}},\
  \bibinfo {pages} {285} (\bibinfo {year} {1985})}\BibitemShut {NoStop}%
\bibitem [{\citenamefont {Garzon}\ \emph {et~al.}(2026)\citenamefont {Garzon},
  \citenamefont {Zhang}, \citenamefont {Kopteva},\ and\ \citenamefont
  {Witek}}]{garzon2026charged}%
  \BibitemOpen
  \bibfield  {author} {\bibinfo {author} {\bibfnamefont {D.~N.}\ \bibnamefont
  {Garzon}}, \bibinfo {author} {\bibfnamefont {J.}~\bibnamefont {Zhang}},
  \bibinfo {author} {\bibfnamefont {E.}~\bibnamefont {Kopteva}},\ and\ \bibinfo
  {author} {\bibfnamefont {H.}~\bibnamefont {Witek}},\ }\bibfield  {title}
  {\bibinfo {title} {Charged black holes embedded in matter with anisotropic
  pressure: Horizon structure and quasinormal mode spectra},\ }\href@noop {}
  {\bibfield  {journal} {\bibinfo  {journal} {arXiv preprint arXiv:2607.05550}\
  } (\bibinfo {year} {2026})}\BibitemShut {NoStop}%
\bibitem [{\citenamefont {Baydin}\ \emph {et~al.}(2018)\citenamefont {Baydin},
  \citenamefont {Pearlmutter}, \citenamefont {Radul},\ and\ \citenamefont
  {Siskind}}]{baydin2018automatic}%
  \BibitemOpen
  \bibfield  {author} {\bibinfo {author} {\bibfnamefont {A.~G.}\ \bibnamefont
  {Baydin}}, \bibinfo {author} {\bibfnamefont {B.~A.}\ \bibnamefont
  {Pearlmutter}}, \bibinfo {author} {\bibfnamefont {A.~A.}\ \bibnamefont
  {Radul}},\ and\ \bibinfo {author} {\bibfnamefont {J.~M.}\ \bibnamefont
  {Siskind}},\ }\bibfield  {title} {\bibinfo {title} {Automatic differentiation
  in machine learning: a survey},\ }\href@noop {} {\bibfield  {journal}
  {\bibinfo  {journal} {Journal of Machine Learning Research}\ }\textbf
  {\bibinfo {volume} {18}},\ \bibinfo {pages} {1} (\bibinfo {year}
  {2018})}\BibitemShut {NoStop}%
\bibitem [{\citenamefont {Griewank}\ and\ \citenamefont
  {Walther}(2008)}]{griewank2008evaluating}%
  \BibitemOpen
  \bibfield  {author} {\bibinfo {author} {\bibfnamefont {A.}~\bibnamefont
  {Griewank}}\ and\ \bibinfo {author} {\bibfnamefont {A.}~\bibnamefont
  {Walther}},\ }\href@noop {} {\emph {\bibinfo {title} {Evaluating derivatives:
  principles and techniques of algorithmic differentiation}}}\ (\bibinfo
  {publisher} {SIAM},\ \bibinfo {year} {2008})\BibitemShut {NoStop}%
\bibitem [{\citenamefont {Carleo}\ \emph {et~al.}(2019)\citenamefont {Carleo},
  \citenamefont {Cirac}, \citenamefont {Cranmer}, \citenamefont {Daudet},
  \citenamefont {Schuld}, \citenamefont {Tishby}, \citenamefont
  {Vogt-Maranto},\ and\ \citenamefont {Zdeborov{\'a}}}]{carleo2019machine}%
  \BibitemOpen
  \bibfield  {author} {\bibinfo {author} {\bibfnamefont {G.}~\bibnamefont
  {Carleo}}, \bibinfo {author} {\bibfnamefont {I.}~\bibnamefont {Cirac}},
  \bibinfo {author} {\bibfnamefont {K.}~\bibnamefont {Cranmer}}, \bibinfo
  {author} {\bibfnamefont {L.}~\bibnamefont {Daudet}}, \bibinfo {author}
  {\bibfnamefont {M.}~\bibnamefont {Schuld}}, \bibinfo {author} {\bibfnamefont
  {N.}~\bibnamefont {Tishby}}, \bibinfo {author} {\bibfnamefont
  {L.}~\bibnamefont {Vogt-Maranto}},\ and\ \bibinfo {author} {\bibfnamefont
  {L.}~\bibnamefont {Zdeborov{\'a}}},\ }\bibfield  {title} {\bibinfo {title}
  {Machine learning and the physical sciences},\ }\href@noop {} {\bibfield
  {journal} {\bibinfo  {journal} {Reviews of Modern Physics}\ }\textbf
  {\bibinfo {volume} {91}},\ \bibinfo {pages} {045002} (\bibinfo {year}
  {2019})}\BibitemShut {NoStop}%
\bibitem [{\citenamefont {Sapienza}\ \emph {et~al.}(2026)\citenamefont
  {Sapienza}, \citenamefont {Bolibar}, \citenamefont {Sch{\"a}fer},
  \citenamefont {Groenke}, \citenamefont {Pal}, \citenamefont {Boussange},
  \citenamefont {Heimbach}, \citenamefont {Hooker}, \citenamefont {P{\'e}rez},
  \citenamefont {Persson},\ and\ \citenamefont {Rackauckas}}]{Sapienza_2026}%
  \BibitemOpen
  \bibfield  {author} {\bibinfo {author} {\bibfnamefont {F.}~\bibnamefont
  {Sapienza}}, \bibinfo {author} {\bibfnamefont {J.}~\bibnamefont {Bolibar}},
  \bibinfo {author} {\bibfnamefont {F.}~\bibnamefont {Sch{\"a}fer}}, \bibinfo
  {author} {\bibfnamefont {B.}~\bibnamefont {Groenke}}, \bibinfo {author}
  {\bibfnamefont {A.}~\bibnamefont {Pal}}, \bibinfo {author} {\bibfnamefont
  {V.}~\bibnamefont {Boussange}}, \bibinfo {author} {\bibfnamefont
  {P.}~\bibnamefont {Heimbach}}, \bibinfo {author} {\bibfnamefont
  {G.}~\bibnamefont {Hooker}}, \bibinfo {author} {\bibfnamefont
  {F.}~\bibnamefont {P{\'e}rez}}, \bibinfo {author} {\bibfnamefont {P.-O.}\
  \bibnamefont {Persson}},\ and\ \bibinfo {author} {\bibfnamefont
  {C.}~\bibnamefont {Rackauckas}},\ }\bibfield  {title} {\bibinfo {title}
  {Differentiable programming for differential equations: A review},\ }\href
  {https://doi.org/10.1137/24M1669062} {\bibfield  {journal} {\bibinfo
  {journal} {SIAM Review}\ }\textbf {\bibinfo {volume} {68}},\ \bibinfo {pages}
  {749} (\bibinfo {year} {2026})}\BibitemShut {NoStop}%
\bibitem [{\citenamefont {Aehle}\ \emph {et~al.}(2025)\citenamefont {Aehle}
  \emph {et~al.}}]{MODE:2023ekf}%
  \BibitemOpen
  \bibfield  {author} {\bibinfo {author} {\bibfnamefont {M.}~\bibnamefont
  {Aehle}} \emph {et~al.} (\bibinfo {collaboration} {MODE}),\ }\bibfield
  {title} {\bibinfo {title} {{Progress in end-to-end optimization of
  fundamental physics experimental apparata with differentiable programming}},\
  }\href {https://doi.org/10.1016/j.revip.2025.100120} {\bibfield  {journal}
  {\bibinfo  {journal} {Rev. Phys.}\ }\textbf {\bibinfo {volume} {13}},\
  \bibinfo {pages} {100120} (\bibinfo {year} {2025})},\ \Eprint
  {https://arxiv.org/abs/2310.05673} {arXiv:2310.05673 [physics.ins-det]}
  \BibitemShut {NoStop}%
\bibitem [{\citenamefont {Paszke}\ \emph {et~al.}(2019)\citenamefont {Paszke},
  \citenamefont {Gross}, \citenamefont {Massa}, \citenamefont {Lerer},
  \citenamefont {Bradbury}, \citenamefont {Chanan}, \citenamefont {Killeen},
  \citenamefont {Lin}, \citenamefont {Gimelshein}, \citenamefont {Antiga},
  \citenamefont {Desmaison}, \citenamefont {Kopf}, \citenamefont {Yang},
  \citenamefont {DeVito}, \citenamefont {Raison}, \citenamefont {Tejani},
  \citenamefont {Chilamkurthy}, \citenamefont {Steiner}, \citenamefont {Fang},
  \citenamefont {Bai},\ and\ \citenamefont {Chintala}}]{Paszke:2019xhz}%
  \BibitemOpen
  \bibfield  {author} {\bibinfo {author} {\bibfnamefont {A.}~\bibnamefont
  {Paszke}}, \bibinfo {author} {\bibfnamefont {S.}~\bibnamefont {Gross}},
  \bibinfo {author} {\bibfnamefont {F.}~\bibnamefont {Massa}}, \bibinfo
  {author} {\bibfnamefont {A.}~\bibnamefont {Lerer}}, \bibinfo {author}
  {\bibfnamefont {J.}~\bibnamefont {Bradbury}}, \bibinfo {author}
  {\bibfnamefont {G.}~\bibnamefont {Chanan}}, \bibinfo {author} {\bibfnamefont
  {T.}~\bibnamefont {Killeen}}, \bibinfo {author} {\bibfnamefont
  {Z.}~\bibnamefont {Lin}}, \bibinfo {author} {\bibfnamefont {N.}~\bibnamefont
  {Gimelshein}}, \bibinfo {author} {\bibfnamefont {L.}~\bibnamefont {Antiga}},
  \bibinfo {author} {\bibfnamefont {A.}~\bibnamefont {Desmaison}}, \bibinfo
  {author} {\bibfnamefont {A.}~\bibnamefont {Kopf}}, \bibinfo {author}
  {\bibfnamefont {E.}~\bibnamefont {Yang}}, \bibinfo {author} {\bibfnamefont
  {Z.}~\bibnamefont {DeVito}}, \bibinfo {author} {\bibfnamefont
  {M.}~\bibnamefont {Raison}}, \bibinfo {author} {\bibfnamefont
  {A.}~\bibnamefont {Tejani}}, \bibinfo {author} {\bibfnamefont
  {S.}~\bibnamefont {Chilamkurthy}}, \bibinfo {author} {\bibfnamefont
  {B.}~\bibnamefont {Steiner}}, \bibinfo {author} {\bibfnamefont
  {L.}~\bibnamefont {Fang}}, \bibinfo {author} {\bibfnamefont {J.}~\bibnamefont
  {Bai}},\ and\ \bibinfo {author} {\bibfnamefont {S.}~\bibnamefont
  {Chintala}},\ }\bibfield  {title} {\bibinfo {title} {{PyTorch}: An imperative
  style, high-performance deep learning library},\ }in\ \href
  {https://proceedings.neurips.cc/paper_files/paper/2019/file/bdbca288fee7f92f2bfa9f7012727740-Paper.pdf}
  {\emph {\bibinfo {booktitle} {Advances in Neural Information Processing
  Systems}}},\ Vol.~\bibinfo {volume} {32},\ \bibinfo {editor} {edited by\
  \bibinfo {editor} {\bibfnamefont {H.}~\bibnamefont {Wallach}}, \bibinfo
  {editor} {\bibfnamefont {H.}~\bibnamefont {Larochelle}}, \bibinfo {editor}
  {\bibfnamefont {A.}~\bibnamefont {Beygelzimer}}, \bibinfo {editor}
  {\bibfnamefont {F.}~\bibnamefont {d\textquotesingle Alch\'{e}-Buc}}, \bibinfo
  {editor} {\bibfnamefont {E.}~\bibnamefont {Fox}},\ and\ \bibinfo {editor}
  {\bibfnamefont {R.}~\bibnamefont {Garnett}}}\ (\bibinfo  {publisher} {Curran
  Associates, Inc.},\ \bibinfo {year} {2019})\ \Eprint
  {https://arxiv.org/abs/1912.01703} {arXiv:1912.01703 [cs.LG]} \BibitemShut
  {NoStop}%
\bibitem [{\citenamefont {Jones}\ and\ \citenamefont
  {Thron}(1980)}]{jones1980analytic}%
  \BibitemOpen
  \bibfield  {author} {\bibinfo {author} {\bibfnamefont {W.~B.}\ \bibnamefont
  {Jones}}\ and\ \bibinfo {author} {\bibfnamefont {W.~J.}\ \bibnamefont
  {Thron}},\ }\href@noop {} {\emph {\bibinfo {title} {Continued Fractions:
  Analytic Theory and Applications}}},\ \bibinfo {series} {Encyclopedia of
  Mathematics and its Applications}, Vol.~\bibinfo {volume} {11}\ (\bibinfo
  {publisher} {Addison-Wesley Publishing Co.},\ \bibinfo {address} {Reading,
  MA},\ \bibinfo {year} {1980})\ pp.\ \bibinfo {pages} {xxix+428}\BibitemShut
  {NoStop}%
\bibitem [{\citenamefont {Pearce}(1989)}]{pearce1989extended}%
  \BibitemOpen
  \bibfield  {author} {\bibinfo {author} {\bibfnamefont {C.}~\bibnamefont
  {Pearce}},\ }\bibfield  {title} {\bibinfo {title} {Extended continued
  fractions, recurrence relations and two-dimensional markov processes},\
  }\href@noop {} {\bibfield  {journal} {\bibinfo  {journal} {Advances in
  Applied Probability}\ }\textbf {\bibinfo {volume} {21}},\ \bibinfo {pages}
  {357} (\bibinfo {year} {1989})}\BibitemShut {NoStop}%
\bibitem [{\citenamefont {Effros}\ and\ \citenamefont
  {Shen}(1980)}]{effros1980approximately}%
  \BibitemOpen
  \bibfield  {author} {\bibinfo {author} {\bibfnamefont {E.~G.}\ \bibnamefont
  {Effros}}\ and\ \bibinfo {author} {\bibfnamefont {C.-L.}\ \bibnamefont
  {Shen}},\ }\bibfield  {title} {\bibinfo {title} {Approximately finite
  c*-algebras and continued fractions},\ }\href@noop {} {\bibfield  {journal}
  {\bibinfo  {journal} {Indiana University Mathematics Journal}\ }\textbf
  {\bibinfo {volume} {29}},\ \bibinfo {pages} {191} (\bibinfo {year}
  {1980})}\BibitemShut {NoStop}%
\bibitem [{\citenamefont {Lindholm}\ \emph {et~al.}(2022)\citenamefont
  {Lindholm}, \citenamefont {Wahlstr{\"o}m}, \citenamefont {Lindsten},\ and\
  \citenamefont {Sch{\"o}n}}]{lindholm2022machine}%
  \BibitemOpen
  \bibfield  {author} {\bibinfo {author} {\bibfnamefont {A.}~\bibnamefont
  {Lindholm}}, \bibinfo {author} {\bibfnamefont {N.}~\bibnamefont
  {Wahlstr{\"o}m}}, \bibinfo {author} {\bibfnamefont {F.}~\bibnamefont
  {Lindsten}},\ and\ \bibinfo {author} {\bibfnamefont {T.~B.}\ \bibnamefont
  {Sch{\"o}n}},\ }\href@noop {} {\emph {\bibinfo {title} {Machine learning: a
  first course for engineers and scientists}}}\ (\bibinfo  {publisher}
  {Cambridge University Press},\ \bibinfo {year} {2022})\BibitemShut {NoStop}%
\bibitem [{\citenamefont {Zerilli}(1974)}]{Zerilli:1974ai}%
  \BibitemOpen
  \bibfield  {author} {\bibinfo {author} {\bibfnamefont {F.~J.}\ \bibnamefont
  {Zerilli}},\ }\bibfield  {title} {\bibinfo {title} {{Perturbation analysis
  for gravitational and electromagnetic radiation in a Reissner-Nordstr{\"o}m
  geometry}},\ }\href {https://doi.org/10.1103/PhysRevD.9.860} {\bibfield
  {journal} {\bibinfo  {journal} {Phys. Rev. D}\ }\textbf {\bibinfo {volume}
  {9}},\ \bibinfo {pages} {860} (\bibinfo {year} {1974})}\BibitemShut {NoStop}%
\bibitem [{\citenamefont {Liu}\ and\ \citenamefont {Zeng}(2025)}]{Liu:2025reu}%
  \BibitemOpen
  \bibfield  {author} {\bibinfo {author} {\bibfnamefont {H.-F.}\ \bibnamefont
  {Liu}}\ and\ \bibinfo {author} {\bibfnamefont {D.-f.}\ \bibnamefont {Zeng}},\
  }\bibfield  {title} {\bibinfo {title} {{Master functions of
  Reissner-Nordstr{\"o}m black hole perturbations and their Darboux
  transformation}},\ }\href {https://doi.org/10.1103/148b-pfqr} {\bibfield
  {journal} {\bibinfo  {journal} {Phys. Rev. D}\ }\textbf {\bibinfo {volume}
  {112}},\ \bibinfo {pages} {044025} (\bibinfo {year} {2025})},\ \Eprint
  {https://arxiv.org/abs/2505.04407} {arXiv:2505.04407 [gr-qc]} \BibitemShut
  {NoStop}%
\bibitem [{\citenamefont {Moncrief}(1975)}]{Moncrief:1975sb}%
  \BibitemOpen
  \bibfield  {author} {\bibinfo {author} {\bibfnamefont {V.}~\bibnamefont
  {Moncrief}},\ }\bibfield  {title} {\bibinfo {title} {{Gauge-invariant
  perturbations of Reissner-Nordstr{\"o}m black holes}},\ }\href
  {https://doi.org/10.1103/PhysRevD.12.1526} {\bibfield  {journal} {\bibinfo
  {journal} {Phys. Rev. D}\ }\textbf {\bibinfo {volume} {12}},\ \bibinfo
  {pages} {1526} (\bibinfo {year} {1975})}\BibitemShut {NoStop}%
\bibitem [{\citenamefont {Bender}\ and\ \citenamefont
  {Orszag}(1999)}]{bender1999advanced}%
  \BibitemOpen
  \bibfield  {author} {\bibinfo {author} {\bibfnamefont {C.~M.}\ \bibnamefont
  {Bender}}\ and\ \bibinfo {author} {\bibfnamefont {S.~A.}\ \bibnamefont
  {Orszag}},\ }\href {https://doi.org/10.1007/978-1-4757-3069-2} {\emph
  {\bibinfo {title} {{Advanced Mathematical Methods for Scientists and
  Engineers I: Asymptotic Methods and Perturbation Theory}}}}\ (\bibinfo
  {publisher} {Springer},\ \bibinfo {address} {New York},\ \bibinfo {year}
  {1999})\BibitemShut {NoStop}%
\bibitem [{\citenamefont {Kokkotas}\ \emph {et~al.}(2011)\citenamefont
  {Kokkotas}, \citenamefont {Konoplya},\ and\ \citenamefont
  {Zhidenko}}]{Kokkotas:2010zd}%
  \BibitemOpen
  \bibfield  {author} {\bibinfo {author} {\bibfnamefont {K.~D.}\ \bibnamefont
  {Kokkotas}}, \bibinfo {author} {\bibfnamefont {R.~A.}\ \bibnamefont
  {Konoplya}},\ and\ \bibinfo {author} {\bibfnamefont {A.}~\bibnamefont
  {Zhidenko}},\ }\bibfield  {title} {\bibinfo {title} {{Quasinormal modes,
  scattering and Hawking radiation of Kerr-Newman black holes in a magnetic
  field}},\ }\href {https://doi.org/10.1103/PhysRevD.83.024031} {\bibfield
  {journal} {\bibinfo  {journal} {Phys. Rev. D}\ }\textbf {\bibinfo {volume}
  {83}},\ \bibinfo {pages} {024031} (\bibinfo {year} {2011})},\ \Eprint
  {https://arxiv.org/abs/1011.1843} {arXiv:1011.1843 [gr-qc]} \BibitemShut
  {NoStop}%
\bibitem [{\citenamefont {Konoplya}\ and\ \citenamefont
  {Zhidenko}(2013)}]{Konoplya:2013rxa}%
  \BibitemOpen
  \bibfield  {author} {\bibinfo {author} {\bibfnamefont {R.~A.}\ \bibnamefont
  {Konoplya}}\ and\ \bibinfo {author} {\bibfnamefont {A.}~\bibnamefont
  {Zhidenko}},\ }\bibfield  {title} {\bibinfo {title} {{Massive charged scalar
  field in the Kerr-Newman background I: quasinormal modes, late-time tails and
  stability}},\ }\href {https://doi.org/10.1103/PhysRevD.88.024054} {\bibfield
  {journal} {\bibinfo  {journal} {Phys. Rev. D}\ }\textbf {\bibinfo {volume}
  {88}},\ \bibinfo {pages} {024054} (\bibinfo {year} {2013})},\ \Eprint
  {https://arxiv.org/abs/1307.1812} {arXiv:1307.1812 [gr-qc]} \BibitemShut
  {NoStop}%
\bibitem [{\citenamefont {Abadi}\ \emph {et~al.}(2016)\citenamefont {Abadi},
  \citenamefont {Barham}, \citenamefont {Chen}, \citenamefont {Chen},
  \citenamefont {Davis}, \citenamefont {Dean}, \citenamefont {Devin},
  \citenamefont {Ghemawat}, \citenamefont {Irving}, \citenamefont {Isard} \emph
  {et~al.}}]{abadi2016tensorflow}%
  \BibitemOpen
  \bibfield  {author} {\bibinfo {author} {\bibfnamefont {M.}~\bibnamefont
  {Abadi}}, \bibinfo {author} {\bibfnamefont {P.}~\bibnamefont {Barham}},
  \bibinfo {author} {\bibfnamefont {J.}~\bibnamefont {Chen}}, \bibinfo {author}
  {\bibfnamefont {Z.}~\bibnamefont {Chen}}, \bibinfo {author} {\bibfnamefont
  {A.}~\bibnamefont {Davis}}, \bibinfo {author} {\bibfnamefont
  {J.}~\bibnamefont {Dean}}, \bibinfo {author} {\bibfnamefont {M.}~\bibnamefont
  {Devin}}, \bibinfo {author} {\bibfnamefont {S.}~\bibnamefont {Ghemawat}},
  \bibinfo {author} {\bibfnamefont {G.}~\bibnamefont {Irving}}, \bibinfo
  {author} {\bibfnamefont {M.}~\bibnamefont {Isard}}, \emph {et~al.},\
  }\bibfield  {title} {\bibinfo {title} {{TensorFlow}: A system for large-scale
  machine learning},\ }in\ \href@noop {} {\emph {\bibinfo {booktitle} {12th
  USENIX symposium on operating systems design and implementation (OSDI 16)}}}\
  (\bibinfo {year} {2016})\ pp.\ \bibinfo {pages} {265--283}\BibitemShut
  {NoStop}%
\bibitem [{\citenamefont {Driscoll}\ and\ \citenamefont
  {Braun}(2017)}]{Driscoll_2017}%
  \BibitemOpen
  \bibfield  {author} {\bibinfo {author} {\bibfnamefont {T.~A.}\ \bibnamefont
  {Driscoll}}\ and\ \bibinfo {author} {\bibfnamefont {R.~J.}\ \bibnamefont
  {Braun}},\ }\href {https://doi.org/10.1137/1.9781611975086} {\emph {\bibinfo
  {title} {Fundamentals of Numerical Computation}}}\ (\bibinfo  {publisher}
  {Society for Industrial and Applied Mathematics},\ \bibinfo {year}
  {2017})\BibitemShut {NoStop}%
\bibitem [{\citenamefont {Griewank}\ \emph {et~al.}(2012)\citenamefont
  {Griewank}, \citenamefont {Kulshreshtha},\ and\ \citenamefont
  {Walther}}]{griewank2012numerical}%
  \BibitemOpen
  \bibfield  {author} {\bibinfo {author} {\bibfnamefont {A.}~\bibnamefont
  {Griewank}}, \bibinfo {author} {\bibfnamefont {K.}~\bibnamefont
  {Kulshreshtha}},\ and\ \bibinfo {author} {\bibfnamefont {A.}~\bibnamefont
  {Walther}},\ }\bibfield  {title} {\bibinfo {title} {On the numerical
  stability of algorithmic differentiation},\ }\href
  {https://doi.org/10.1007/s00607-011-0162-z} {\bibfield  {journal} {\bibinfo
  {journal} {Computing}\ }\textbf {\bibinfo {volume} {94}},\ \bibinfo {pages}
  {125} (\bibinfo {year} {2012})}\BibitemShut
  {NoStop}%
\bibitem [{\citenamefont {Nollert}(1993)}]{Nollert:1993zz}%
  \BibitemOpen
  \bibfield  {author} {\bibinfo {author} {\bibfnamefont {H.-P.}\ \bibnamefont
  {Nollert}},\ }\bibfield  {title} {\bibinfo {title} {{Quasinormal modes of
  Schwarzschild black holes: The determination of quasinormal frequencies with
  very large imaginary parts}},\ }\href
  {https://doi.org/10.1103/PhysRevD.47.5253} {\bibfield  {journal} {\bibinfo
  {journal} {Phys. Rev. D}\ }\textbf {\bibinfo {volume} {47}},\ \bibinfo
  {pages} {5253} (\bibinfo {year} {1993})}\BibitemShut {NoStop}%
\bibitem [{\citenamefont {Berti}\ and\ \citenamefont
  {Kokkotas}(2003)}]{Berti:2003zu}%
  \BibitemOpen
  \bibfield  {author} {\bibinfo {author} {\bibfnamefont {E.}~\bibnamefont
  {Berti}}\ and\ \bibinfo {author} {\bibfnamefont {K.~D.}\ \bibnamefont
  {Kokkotas}},\ }\bibfield  {title} {\bibinfo {title} {{Asymptotic quasinormal
  modes of Reissner-Nordstrom and Kerr black holes}},\ }\href
  {https://doi.org/10.1103/PhysRevD.68.044027} {\bibfield  {journal} {\bibinfo
  {journal} {Phys. Rev. D}\ }\textbf {\bibinfo {volume} {68}},\ \bibinfo
  {pages} {044027} (\bibinfo {year} {2003})},\ \Eprint
  {https://arxiv.org/abs/hep-th/0303029} {arXiv:hep-th/0303029} \BibitemShut
  {NoStop}%
\bibitem [{\citenamefont {{Wolfram Research, Inc.}}(2025)}]{mathematica14}%
  \BibitemOpen
  \bibfield  {author} {\bibinfo {author} {\bibnamefont {{Wolfram Research,
  Inc.}}},\ }\href {https://www.wolfram.com/mathematica} {\bibinfo {title}
  {Mathematica, {V}ersion 14.3}} (\bibinfo {year} {2025}),\ \bibinfo {note}
  {{Champaign}, Illinois}\BibitemShut {NoStop}%
\bibitem [{\citenamefont {Harris}\ \emph {et~al.}(2020)\citenamefont {Harris},
  \citenamefont {Millman}, \citenamefont {van~der Walt}, \citenamefont
  {Gommers}, \citenamefont {Virtanen}, \citenamefont {Cournapeau},
  \citenamefont {Wieser}, \citenamefont {Taylor}, \citenamefont {Berg},
  \citenamefont {Smith}, \citenamefont {Kern}, \citenamefont {Picus},
  \citenamefont {Hoyer}, \citenamefont {van Kerkwijk}, \citenamefont {Brett},
  \citenamefont {Haldane}, \citenamefont {Fern{\'a}ndez~del R{\'i}o},
  \citenamefont {Wiebe}, \citenamefont {Peterson}, \citenamefont
  {G{\'e}rard-Marchant}, \citenamefont {Sheppard}, \citenamefont {Reddy},
  \citenamefont {Weckesser}, \citenamefont {Abbasi}, \citenamefont {Gohlke},\
  and\ \citenamefont {Oliphant}}]{harris2020array}%
  \BibitemOpen
  \bibfield  {author} {\bibinfo {author} {\bibfnamefont {C.~R.}\ \bibnamefont
  {Harris}}, \bibinfo {author} {\bibfnamefont {K.~J.}\ \bibnamefont {Millman}},
  \bibinfo {author} {\bibfnamefont {S.~J.}\ \bibnamefont {van~der Walt}},
  \bibinfo {author} {\bibfnamefont {R.}~\bibnamefont {Gommers}}, \bibinfo
  {author} {\bibfnamefont {P.}~\bibnamefont {Virtanen}}, \bibinfo {author}
  {\bibfnamefont {D.}~\bibnamefont {Cournapeau}}, \bibinfo {author}
  {\bibfnamefont {E.}~\bibnamefont {Wieser}}, \bibinfo {author} {\bibfnamefont
  {J.}~\bibnamefont {Taylor}}, \bibinfo {author} {\bibfnamefont
  {S.}~\bibnamefont {Berg}}, \bibinfo {author} {\bibfnamefont {N.~J.}\
  \bibnamefont {Smith}}, \bibinfo {author} {\bibfnamefont {R.}~\bibnamefont
  {Kern}}, \bibinfo {author} {\bibfnamefont {M.}~\bibnamefont {Picus}},
  \bibinfo {author} {\bibfnamefont {S.}~\bibnamefont {Hoyer}}, \bibinfo
  {author} {\bibfnamefont {M.~H.}\ \bibnamefont {van Kerkwijk}}, \bibinfo
  {author} {\bibfnamefont {M.}~\bibnamefont {Brett}}, \bibinfo {author}
  {\bibfnamefont {A.}~\bibnamefont {Haldane}}, \bibinfo {author} {\bibfnamefont
  {J.}~\bibnamefont {Fern{\'a}ndez~del R{\'i}o}}, \bibinfo {author}
  {\bibfnamefont {M.}~\bibnamefont {Wiebe}}, \bibinfo {author} {\bibfnamefont
  {P.}~\bibnamefont {Peterson}}, \bibinfo {author} {\bibfnamefont
  {P.}~\bibnamefont {G{\'e}rard-Marchant}}, \bibinfo {author} {\bibfnamefont
  {K.}~\bibnamefont {Sheppard}}, \bibinfo {author} {\bibfnamefont
  {T.}~\bibnamefont {Reddy}}, \bibinfo {author} {\bibfnamefont
  {W.}~\bibnamefont {Weckesser}}, \bibinfo {author} {\bibfnamefont
  {H.}~\bibnamefont {Abbasi}}, \bibinfo {author} {\bibfnamefont
  {C.}~\bibnamefont {Gohlke}},\ and\ \bibinfo {author} {\bibfnamefont {T.~E.}\
  \bibnamefont {Oliphant}},\ }\bibfield  {title} {\bibinfo {title} {Array
  programming with {NumPy}},\ }\href
  {https://doi.org/10.1038/s41586-020-2649-2} {\bibfield  {journal} {\bibinfo
  {journal} {Nature}\ }\textbf {\bibinfo {volume} {585}},\ \bibinfo {pages}
  {357} (\bibinfo {year} {2020})}\BibitemShut {NoStop}%
\bibitem [{\citenamefont {Virtanen}\ \emph {et~al.}(2020)\citenamefont
  {Virtanen}, \citenamefont {Gommers}, \citenamefont {Oliphant}, \citenamefont
  {Haberland}, \citenamefont {Reddy}, \citenamefont {Cournapeau}, \citenamefont
  {Burovski}, \citenamefont {Peterson}, \citenamefont {Weckesser},
  \citenamefont {Bright}, \citenamefont {{van der Walt}}, \citenamefont
  {Brett}, \citenamefont {Wilson}, \citenamefont {Millman}, \citenamefont
  {Mayorov}, \citenamefont {Nelson}, \citenamefont {Jones}, \citenamefont
  {Kern}, \citenamefont {Larson}, \citenamefont {Carey}, \citenamefont {Polat},
  \citenamefont {Feng}, \citenamefont {Moore}, \citenamefont {{VanderPlas}},
  \citenamefont {Laxalde}, \citenamefont {Perktold}, \citenamefont {Cimrman},
  \citenamefont {Henriksen}, \citenamefont {Quintero}, \citenamefont {Harris},
  \citenamefont {Archibald}, \citenamefont {Ribeiro}, \citenamefont
  {Pedregosa}, \citenamefont {{van Mulbregt}},\ and\ \citenamefont {{SciPy 1.0
  Contributors}}}]{2020SciPy-NMeth}%
  \BibitemOpen
  \bibfield  {author} {\bibinfo {author} {\bibfnamefont {P.}~\bibnamefont
  {Virtanen}}, \bibinfo {author} {\bibfnamefont {R.}~\bibnamefont {Gommers}},
  \bibinfo {author} {\bibfnamefont {T.~E.}\ \bibnamefont {Oliphant}}, \bibinfo
  {author} {\bibfnamefont {M.}~\bibnamefont {Haberland}}, \bibinfo {author}
  {\bibfnamefont {T.}~\bibnamefont {Reddy}}, \bibinfo {author} {\bibfnamefont
  {D.}~\bibnamefont {Cournapeau}}, \bibinfo {author} {\bibfnamefont
  {E.}~\bibnamefont {Burovski}}, \bibinfo {author} {\bibfnamefont
  {P.}~\bibnamefont {Peterson}}, \bibinfo {author} {\bibfnamefont
  {W.}~\bibnamefont {Weckesser}}, \bibinfo {author} {\bibfnamefont
  {J.}~\bibnamefont {Bright}}, \bibinfo {author} {\bibfnamefont {S.~J.}\
  \bibnamefont {{van der Walt}}}, \bibinfo {author} {\bibfnamefont
  {M.}~\bibnamefont {Brett}}, \bibinfo {author} {\bibfnamefont
  {J.}~\bibnamefont {Wilson}}, \bibinfo {author} {\bibfnamefont {K.~J.}\
  \bibnamefont {Millman}}, \bibinfo {author} {\bibfnamefont {N.}~\bibnamefont
  {Mayorov}}, \bibinfo {author} {\bibfnamefont {A.~R.~J.}\ \bibnamefont
  {Nelson}}, \bibinfo {author} {\bibfnamefont {E.}~\bibnamefont {Jones}},
  \bibinfo {author} {\bibfnamefont {R.}~\bibnamefont {Kern}}, \bibinfo {author}
  {\bibfnamefont {E.}~\bibnamefont {Larson}}, \bibinfo {author} {\bibfnamefont
  {C.~J.}\ \bibnamefont {Carey}}, \bibinfo {author} {\bibfnamefont
  {{\.I}.}~\bibnamefont {Polat}}, \bibinfo {author} {\bibfnamefont
  {Y.}~\bibnamefont {Feng}}, \bibinfo {author} {\bibfnamefont {E.~W.}\
  \bibnamefont {Moore}}, \bibinfo {author} {\bibfnamefont {J.}~\bibnamefont
  {{VanderPlas}}}, \bibinfo {author} {\bibfnamefont {D.}~\bibnamefont
  {Laxalde}}, \bibinfo {author} {\bibfnamefont {J.}~\bibnamefont {Perktold}},
  \bibinfo {author} {\bibfnamefont {R.}~\bibnamefont {Cimrman}}, \bibinfo
  {author} {\bibfnamefont {I.}~\bibnamefont {Henriksen}}, \bibinfo {author}
  {\bibfnamefont {E.~A.}\ \bibnamefont {Quintero}}, \bibinfo {author}
  {\bibfnamefont {C.~R.}\ \bibnamefont {Harris}}, \bibinfo {author}
  {\bibfnamefont {A.~M.}\ \bibnamefont {Archibald}}, \bibinfo {author}
  {\bibfnamefont {A.~H.}\ \bibnamefont {Ribeiro}}, \bibinfo {author}
  {\bibfnamefont {F.}~\bibnamefont {Pedregosa}}, \bibinfo {author}
  {\bibfnamefont {P.}~\bibnamefont {{van Mulbregt}}},\ and\ \bibinfo {author}
  {\bibnamefont {{SciPy 1.0 Contributors}}},\ }\bibfield  {title} {\bibinfo
  {title} {{{SciPy} 1.0: Fundamental Algorithms for Scientific Computing in
  Python}},\ }\href {https://doi.org/10.1038/s41592-019-0686-2} {\bibfield
  {journal} {\bibinfo  {journal} {Nature Methods}\ }\textbf {\bibinfo {volume}
  {17}},\ \bibinfo {pages} {261} (\bibinfo {year} {2020})}\BibitemShut
  {NoStop}%
\bibitem [{\citenamefont {Sutskever}\ \emph {et~al.}(2013)\citenamefont
  {Sutskever}, \citenamefont {Martens}, \citenamefont {Dahl},\ and\
  \citenamefont {Hinton}}]{sutskever13}%
  \BibitemOpen
  \bibfield  {author} {\bibinfo {author} {\bibfnamefont {I.}~\bibnamefont
  {Sutskever}}, \bibinfo {author} {\bibfnamefont {J.}~\bibnamefont {Martens}},
  \bibinfo {author} {\bibfnamefont {G.}~\bibnamefont {Dahl}},\ and\ \bibinfo
  {author} {\bibfnamefont {G.}~\bibnamefont {Hinton}},\ }\bibfield  {title}
  {\bibinfo {title} {On the importance of initialization and momentum in deep
  learning},\ }in\ \href {https://proceedings.mlr.press/v28/sutskever13.html}
  {\emph {\bibinfo {booktitle} {Proceedings of the 30th International
  Conference on Machine Learning}}},\ \bibinfo {series} {Proceedings of Machine
  Learning Research}, Vol.~\bibinfo {volume} {28},\ \bibinfo {editor} {edited
  by\ \bibinfo {editor} {\bibfnamefont {S.}~\bibnamefont {Dasgupta}}\ and\
  \bibinfo {editor} {\bibfnamefont {D.}~\bibnamefont {McAllester}}}\ (\bibinfo
  {publisher} {PMLR},\ \bibinfo {address} {Atlanta, Georgia, USA},\ \bibinfo
  {year} {2013})\ pp.\ \bibinfo {pages} {1139--1147}\BibitemShut {NoStop}%
\bibitem [{\citenamefont {Ruder}(2016)}]{ruder2016overview}%
  \BibitemOpen
  \bibfield  {author} {\bibinfo {author} {\bibfnamefont {S.}~\bibnamefont
  {Ruder}},\ }\bibfield  {title} {\bibinfo {title} {An overview of gradient
  descent optimization algorithms},\ }\href@noop {} {\bibfield  {journal}
  {\bibinfo  {journal} {arXiv preprint arXiv:1609.04747}\ } (\bibinfo {year}
  {2016})}\BibitemShut {NoStop}%
\bibitem [{\citenamefont {Kingma}\ and\ \citenamefont
  {Ba}(2015)}]{Kingma:2014vow}%
  \BibitemOpen
  \bibfield  {author} {\bibinfo {author} {\bibfnamefont {D.~P.}\ \bibnamefont
  {Kingma}}\ and\ \bibinfo {author} {\bibfnamefont {J.}~\bibnamefont {Ba}},\
  }\bibfield  {title} {\bibinfo {title} {Adam: A method for stochastic
  optimization},\ }in\ \href@noop {} {\emph {\bibinfo {booktitle}
  {International Conference on Learning Representations}}}\ (\bibinfo {year}
  {2015})\ \Eprint {https://arxiv.org/abs/1412.6980} {arXiv:1412.6980 [cs.LG]}
  \BibitemShut {NoStop}%
\bibitem [{\citenamefont {Loshchilov}\ and\ \citenamefont
  {Hutter}(2019)}]{Loshchilov:2017bsp}%
  \BibitemOpen
  \bibfield  {author} {\bibinfo {author} {\bibfnamefont {I.}~\bibnamefont
  {Loshchilov}}\ and\ \bibinfo {author} {\bibfnamefont {F.}~\bibnamefont
  {Hutter}},\ }\bibfield  {title} {\bibinfo {title} {Decoupled weight decay
  regularization},\ }in\ \href@noop {} {\emph {\bibinfo {booktitle}
  {International Conference on Learning Representations}}}\ (\bibinfo {year}
  {2019})\ \Eprint {https://arxiv.org/abs/1711.05101} {arXiv:1711.05101
  [cs.LG]} \BibitemShut {NoStop}%
\bibitem [{\citenamefont {Nocedal}\ and\ \citenamefont
  {Wright}(2006)}]{nocedal2006numerical}%
  \BibitemOpen
  \bibfield  {author} {\bibinfo {author} {\bibfnamefont {J.}~\bibnamefont
  {Nocedal}}\ and\ \bibinfo {author} {\bibfnamefont {S.~J.}\ \bibnamefont
  {Wright}},\ }\href@noop {} {\emph {\bibinfo {title} {Numerical
  optimization}}}\ (\bibinfo  {publisher} {Springer},\ \bibinfo {year}
  {2006})\BibitemShut {NoStop}%
\bibitem [{\citenamefont {Bottou}\ \emph {et~al.}(2018)\citenamefont {Bottou},
  \citenamefont {Curtis},\ and\ \citenamefont
  {Nocedal}}]{bottou2018optimization}%
  \BibitemOpen
  \bibfield  {author} {\bibinfo {author} {\bibfnamefont {L.}~\bibnamefont
  {Bottou}}, \bibinfo {author} {\bibfnamefont {F.~E.}\ \bibnamefont {Curtis}},\
  and\ \bibinfo {author} {\bibfnamefont {J.}~\bibnamefont {Nocedal}},\
  }\bibfield  {title} {\bibinfo {title} {Optimization methods for large-scale
  machine learning},\ }\href@noop {} {\bibfield  {journal} {\bibinfo  {journal}
  {SIAM review}\ }\textbf {\bibinfo {volume} {60}},\ \bibinfo {pages} {223}
  (\bibinfo {year} {2018})}\BibitemShut {NoStop}%
\end{thebibliography}%

\appendix

\section{Optimizers}\label{app:optimizers}

In this section, we summarize the gradient-based minimizers used to find
the quasinormal frequencies by minimizing the absolute loss
$\mathcal{L}_N(\omega)=|J_N(\omega)|$ defined in
Eq.~\eqref{eq:rn_absolute_loss}.
For each method, we first describe the general update rule and then give
the implementation details and parameter choices used in our calculations.

In the updates
below, $x_k$ denotes the pair of real frequency components at iteration $k$,
and $\mathcal{L}(x_k)$ denotes the loss at that iterate.

\subsection{Gradient descent with Nesterov momentum}
\label{app:sub:optimizers:SGD}

We use gradient descent with Nesterov momentum as implemented in PyTorch
v2.6.0 (\texttt{nesterov=True}). This update differs from that of Sutskever et al.~\cite{sutskever13}.
We retain the PyTorch name \SGD{} and use the full gradient at each step.

On the first step, PyTorch's built-in \SGD{} optimizer initializes the
momentum buffer with the gradient at the initial guess $x_1$
($m_1=\nabla\mathcal{L}(x_1)$). It then computes the Nesterov direction
$\tilde m_1=\mu m_1+\nabla\mathcal{L}(x_1)$, where $\mu$ is the
momentum coefficient. The first update is $x_2=x_1-\alpha_1\tilde m_1$,
with initial step size $\alpha_1$. For $k>1$, the momentum update is

\begin{equation}\label{eq:SGD:momentum1}
    m_{k} = \mu m_{k-1} + \nabla \mathcal{L}(x_{k}).
\end{equation}
The Nesterov correction is

\begin{equation}\label{eq:SGD:momentum2}
    \tilde{m}_{k} = \mu m_{k} + \nabla \mathcal{L}(x_{k}),
\end{equation}
where $m_k$ is given in Eq.~\eqref{eq:SGD:momentum1}. The parameter update is
\begin{equation}\label{eq:SGD:update}
    x_{k+1} = x_{k} - \alpha_k \tilde{m}_{k},
\end{equation}
where $\alpha_k$ is the step size at iteration $k$. Momentum reinforces
gradient components that retain their direction across steps and damps
oscillations in directions where the gradient changes sign. This can
reduce oscillations near minima where the loss is much steeper in one
direction than in another~\cite{ruder2016overview,sutskever13}. 

For the timing comparison in Figure~\ref{fig:error_vs_time_minimizers_Q_0p495_real},
we use momentum $\mu=0.5$, zero dampening, and zero weight decay.
We start with a learning rate of $\alpha_1=10^{-5}$ and perform at most
5000 updates.
After each update, we multiply the learning rate by $\gamma=0.9$,
so that $\alpha_k=\alpha_1\gamma^{k-1}$.

\subsection{Adaptive moment estimation with decoupled weight decay}
\label{app:sub:optimizers:AdamW}

\Adam{} adapts the effective learning rate of each parameter using estimates
of the first and second gradient moments~\cite{Kingma:2014vow}.
\AdamW{} applies weight decay directly to the parameters, separately
from the gradient update~\cite{Loshchilov:2017bsp}.

We use PyTorch's built-in \AdamW{} optimizer to perform the parameter updates.
All operations on vectors are performed componentwise.
At step $k$, the gradient and its first and second moment estimates are
\begin{equation}\label{eq:AdamW}
\begin{aligned}
g_k &= \nabla \mathcal{L}(x_{k}), \\
m_k &= \beta_1 m_{k-1} + (1-\beta_1)g_k, \qquad \beta_1\in [0,1), \\
v_k &= \beta_2 v_{k-1} + (1-\beta_2)g_k^2, \qquad \beta_2\in [0,1),
\end{aligned}
\end{equation}
with constant decay factors $\beta_1$ and $\beta_2$. Initializing
$m_0=v_0=0$ biases both estimates toward zero at early steps.
The bias-corrected estimates are
\begin{equation}\label{eq:AdamW:bias}
    \begin{aligned}
    \hat{m}_k &= \frac{m_k}{1- \beta_1^k}, \\
    \hat{v}_k &= \frac{v_k}{1- \beta_2^k}, 
\end{aligned}
\end{equation}
which give the parameter update
\begin{equation}\label{eq:AdamW:update}
x_{k+1} = x_{k} - \alpha_k \left( \frac{\hat{m}_k}{\sqrt{\hat{v}_k}+\epsilon} + \lambda x_{k} \right),
\end{equation}
where $\alpha_k$ is the scalar learning rate at step $k \geq 1$, $\lambda$ is the weight-decay coefficient, $\epsilon$ is a small constant added to avoid division by zero, and the square-root operation in Eq.~\eqref{eq:AdamW:update} is applied componentwise to the vector $\hat{v}_k$.
As in Eq.~\eqref{eq:SGD:momentum1}, $m_k$ accumulates momentum.
The factor
$$
\frac{\hat m_k}{\sqrt{\hat v_k}+\epsilon}
$$
scales the update separately for each parameter. 

For the timing comparison in Figure~\ref{fig:error_vs_time_minimizers_Q_0p495_real},
we use $\beta_1=0.5$, $\beta_2=0.999$, and $\epsilon=10^{-8}$.
We set the weight-decay coefficient to $\lambda=0$, so the \AdamW{}
update reduces to the \Adam{} update. We start with a learning rate of
$\alpha_1=2.5\times10^{-5}$ and perform at most 5000 updates.
Before each optimizer step, we set the scalar learning rate to
$\alpha_k=\alpha_1\mathcal{L}(x_k)/\mathcal{L}(x_1)$.

\subsection{The Broyden--Fletcher--Goldfarb--Shanno method and its limited-memory variant}
\label{app:sub:LBFGS}

We use PyTorch's built-in \LBFGS{} optimizer.
\BFGS{} and \LBFGS{} use a symmetric positive definite
approximation $B_k$ to the inverse Hessian to choose the search direction
$p_k=-B_k\nabla\mathcal{L}(x_k)$. The next iterate is
$x_{k+1}=x_k+\alpha_k p_k$, where $\alpha_k$ is the step size.
Both methods use the displacement $s_k=x_{k+1}-x_k$ and the gradient
change $y_k=\nabla\mathcal{L}(x_{k+1})-\nabla\mathcal{L}(x_k)$
to estimate curvature. \LBFGS{} stores up to $m$ accepted pairs
$(s_k,y_k)$, where $m$ is the history size.

The line search seeks a step size $\alpha_k$ satisfying the strong Wolfe conditions

\begin{equation}
   \label{eq:lbfgs_strong_wolfe}
   \begin{aligned}
    \mathcal{L}\left(x_k+\alpha_k p_k\right) &\leq \mathcal{L}\left(x_k\right)+c_1 \alpha_k \nabla  \mathcal{L}\left(x_k\right)^{\top} p_k, \\
    \left|\nabla  \mathcal{L} \left(x_k+\alpha_k p_k\right)^{\top} p_k\right| &\leq c_2\left|\nabla  \mathcal{L}\left(x_k\right)^{\top} p_k\right|,
\end{aligned} 
\end{equation}
with $0 < c_1 < c_2 < 1$. These conditions ensure sufficient decrease in the function value and reduce the magnitude of the directional derivative along the search direction.
See Ref.~\cite{nocedal2006numerical} for details on \LBFGS{}.

The quasi-Newton methods \BFGS{} and \LBFGS{} use previous updates
to the trial frequency and the corresponding changes in the loss
gradient to choose the next search direction~\cite{bottou2018optimization}.

At each internal \LBFGS{} iteration $k$, PyTorch uses the learning-rate
parameter $\mathrm{lr}_k$ to choose the initial trial step size
$\alpha_k^{(0)}$. On the optimizer's first internal iteration, it sets
\begin{equation}
    \label{eq:lbfgs_initial_trial_step}
    \alpha_1^{(0)} = \mathrm{lr}_1 \min\!\left(1, \frac{1}{\|g_1\|_1}\right),
\end{equation}
where $g_1=\nabla\mathcal{L}(x_1)$ is the gradient at the initial guess
and $\|g_1\|_1$ is the sum of the absolute values of its components.
On all subsequent internal iterations, the trial step size is
$\alpha_k^{(0)}=\mathrm{lr}_k$. The optimizer uses the step size
$\alpha_k$ returned by the line search to compute $x_{k+1}$.

For the \LBFGS{} results in Figures~\ref{fig:extremal_qnm_vs_Q},
\ref{fig:error_vs_time_minimizers_Q_0p495_real},
\ref{fig:truncation_error_Q_0p499995_far_omega},
\ref{fig:error_convergence_lbfgs_multiQ_omega}, and
\ref{fig:initial_condition_basins}(c), we use a strong Wolfe line
search and allow at most 500 outer optimizer steps. We set both the
gradient and change tolerances in PyTorch to $10^{-20}$.

For the timing comparison in
Figure~\ref{fig:error_vs_time_minimizers_Q_0p495_real},
we set the history size to $m=100$, with limits of one internal
iteration and 25 function evaluations per optimizer step.
We empirically tune the learning-rate schedule to reduce computational
time. We set the learning-rate parameter
to $5\times10^{-5}$ for the first three optimizer steps
and to $0.1$ for the fourth. We multiply it by $0.9$
at each subsequent step.

For the \FD{}--\BFGS{} calculations, we use SciPy's full-memory \BFGS{}
optimizer to minimize the absolute loss $\mathcal{L}_N(\omega)=|J_N(\omega)|$
defined in Eq.~\eqref{eq:rn_absolute_loss}. SciPy estimates the loss gradient
using three-point centered finite differences.
We use this method to compute the basin of attraction
shown in Figure~\ref{fig:initial_condition_basins}(b).

\section{Physical setup: Reissner--Nordström perturbations}
\label{app:physical_setup}
We summarize the axial perturbation equations for a \RN{} \bh{}~\cite{Liu:2025reu}
and Leaver's continued-fraction method for computing its \QNM{} frequencies~\cite{Leaver:1990zz}.
\subsection{Background spacetime}

The \RN{} metric in the dimensionless coordinates indicated in
Sec.~\ref{sec:applications:RN:BH} is
\begin{equation}
\begin{aligned}
ds^2 &= -f(r)\,dt^2+f(r)^{-1}\,dr^2+r^2d\Omega^2,\\
f(r) &= 1-\frac{1}{r}+\frac{Q^2}{r^2}.
\end{aligned}
\label{eq:rn_metric}
\end{equation}
Here, $d\Omega^2$ is the unit-sphere
metric.
For \bh{} charges $0<|Q|<1/2$, the event horizon
is at $r_+=(1+\sqrt{1-4Q^2})/2$, and the Cauchy horizon is at
$r_-=(1-\sqrt{1-4Q^2})/2$. In the Schwarzschild limit ($Q=0$),
the only horizon is at $r_+=1$, and $r=0$ is the curvature singularity.

\subsection{Axial perturbations and master equations}

We linearize the Einstein--Maxwell equations about the \RN{} background
for coupled axial (odd-parity) metric and electromagnetic perturbations.
We write $\tilde g_{\mu\nu}=g_{\mu\nu}+h_{\mu\nu}$ and
$\tilde A_\mu=\bar A_\mu+\delta A_\mu$, where $g_{\mu\nu}$ is the
metric in Eq.~\eqref{eq:rn_metric} and $\bar A=\bar A_\mu dx^\mu$ is
the background potential. Greek indices run over $(t,r,\theta,\phi)$.

We expand the axial perturbations in vector and tensor spherical
harmonics $X_A^{\ell m}$ and $X_{AB}^{\ell m}$, constructed from
the scalar spherical harmonics $Y_{\ell m}$~\cite{Liu:2025reu}.
Here, $A,B\in\{\theta,\phi\}$ are angular indices, and $\ell$
and $m$ are the multipole and azimuthal indices.

For a single $(\ell,m)$ mode, the axial perturbations take the
form~\cite{Zerilli:1974ai,Liu:2025reu}
\begin{equation}
\begin{aligned}
h_{tA}&=h_0(r)X_A^{\ell m}e^{-i\omega t},\\
h_{rA}&=h_1(r)X_A^{\ell m}e^{-i\omega t},\\
h_{AB}&=h_2(r)X_{AB}^{\ell m}e^{-i\omega t},\\
\delta A_A&=\mathcal{A}(r)X_A^{\ell m}e^{-i\omega t}.
\end{aligned}
\label{eq:rn_axial_mode_ansatz}
\end{equation}
Here, $\omega$ is the complex frequency, and $h_0$, $h_1$, $h_2$, and
$\mathcal{A}$ are radial amplitudes with implicit $(\ell,m)$ labels.
All other independent axial components vanish.

For $\ell\geq2$, the linearized Einstein--Maxwell equations reduce to
two decoupled master equations~\cite{Zerilli:1974ai,Moncrief:1975sb}; see also Eq.~(1) of Ref.~\cite{Leaver:1990zz}.
In the time domain, these equations take the form
\begin{equation}
\left[-\partial_t^2+\partial_{r_*}^2-V_\pm(r)\right]\Psi_\pm(t,r)=0.
\label{eq:rn_time_master_app}
\end{equation}
For each master function, we separate the time and radial
dependence using the harmonic ansatz
\begin{equation}
\Psi_\pm(t,r)=e^{-i\omega t}Z_\pm(r),
\label{eq:rn_mode_ansatz_app}
\end{equation}
where $\omega$ is the complex frequency and $Z_\pm(r)$
is the radial amplitude. Substituting this ansatz into
Eq.~\eqref{eq:rn_time_master_app} gives the radial equations
\begin{equation}
\frac{d^2Z_\pm}{dr_*^2}
+\left[\omega^2-V_\pm(r)\right]Z_\pm=0,
\qquad
\frac{dr_*}{dr}=\frac{1}{f(r)},
\label{eq:rn_master_equations}
\end{equation}
where $r_*$ is the tortoise coordinate.
We seek the frequencies for which the radial equation
of the chosen family admits a nonzero solution satisfying
the \QNM{} boundary conditions given below.

The effective potentials
$V_\pm$ and constants $q_\pm$ are
\begin{equation}
\begin{aligned}
V_\pm(r)
&=\frac{f(r)}{r^2}
\left[\ell(\ell+1)-\frac{q_\pm}{r}+\frac{4Q^2}{r^2}\right],\\
q_\pm
&=\frac{3}{2}\pm
\sqrt{\frac{9}{4}+4Q^2(\ell-1)(\ell+2)}.
\end{aligned}
\label{eq:rn_effective_potentials}
\end{equation}

The $-$ and $+$ branches correspond to
Leaver's labels $i=1$ and $i=2$, respectively~\cite{Leaver:1990zz}.
In the Schwarzschild limit ($Q=0$), the $i=1$ family is purely
electromagnetic, and the $i=2$ family is purely gravitational.

For $\ell=1$, the tensor harmonic $X_{AB}^{\ell m}$ vanishes, and there
is no independent radiative gravitational dipole family. The
electromagnetic-led dipole, $(\ell,i)=(1,1)$, obeys the same radial
equation with $q_-=0$ and $V_-(r)|_{\ell=1}=f(r)[2+4Q^2/r^2]/r^2$.
Our benchmark in Table~\ref{tab:adcf_leaver_validation} compares two
cases with Leaver's tabulated frequencies~\cite{Leaver:1990zz}: the
electromagnetic-led dipole, $(\ell,i)=(1,1)$, and the gravitational-led
quadrupole, $(\ell,i)=(2,2)$.

With the time dependence $e^{-i\omega t}$, the \QNM{} boundary
conditions are
\begin{equation}
Z_\pm\sim
\begin{cases}
e^{-i\omega r_*}, & r_*\to-\infty\quad(r\to r_+),\\
e^{+i\omega r_*}, & r_*\to+\infty\quad(r\to\infty).
\end{cases}
\label{eq:rn_qnm_boundary_conditions}
\end{equation}
These conditions describe ingoing waves at the event horizon and
outgoing waves at infinity. 

\subsection{Leaver's continued-fraction construction}

Following Eq.~(3) of Ref.~\cite{Leaver:1990zz}, we write the radial
amplitudes, up to normalization, as
\begin{equation}
\begin{aligned}
Z_\pm(r)
&=\frac{e^{i\omega r}}{r}(r-r_-)^{1+i\omega}
u^\sigma\sum_{k=0}^{\infty}a_k u^k,\\
u&=\frac{r-r_+}{r-r_-},
\qquad
\sigma=-\frac{i\omega r_+^2}{r_+-r_-}.
\end{aligned}
\label{eq:rn_radial_series}
\end{equation}

We substitute the radial ansatz in Eq.~\eqref{eq:rn_radial_series}
into the radial equation~\eqref{eq:rn_master_equations}
and collect terms with the same power of $u$.
Setting the coefficient of each power of $u$ to zero
yields Leaver's four-term recurrence for the series
coefficients $a_k$,
\begin{equation}
\begin{aligned}
\tilde\alpha_0 a_1+\tilde\beta_0 a_0&=0,\\
\tilde\alpha_1 a_2+\tilde\beta_1 a_1+\tilde\gamma_1 a_0&=0,\\
\tilde\alpha_k a_{k+1}+\tilde\beta_k a_k+\tilde\gamma_k a_{k-1}
+\tilde\delta_k a_{k-2}&=0,
\qquad k\geq2.
\end{aligned}
\label{eq:four_term_recurrence}
\end{equation}
Tildes denote the four-term recurrence coefficients.
At zero \bh{} charge ($Q=0$), $\tilde\delta_k$ vanishes.
For $|Q|<1/2$, we obtain the following recurrence
coefficients~\cite{Leaver:1990zz},
\begin{align}
\tilde\alpha_k
&=\left[k^2+2(\sigma+1)k+2\sigma+1\right]r_+,\notag\displaybreak[0]\\
\tilde\beta_k
&=(r_--2)k^2\notag\\*
&\quad+\left[-2-2\sigma(2-r_-)+4i\omega r_+^2+6r_-\right]k\notag\\*
&\quad+q_\pm+2\omega^2r_+^3+4i\omega r_+^2(1+\sigma)\notag\\*
&\quad-2\sigma^2(2-r_+^{-1})
-r_+\ell(\ell+1)-(3-2\sigma)r_-,\notag\displaybreak[0]\\
\tilde\gamma_k
&=(1+r_-)k^2\notag\\*
&\quad+\left[-2i\omega r_+(1+2r_-)+2\sigma(1+r_-)-10r_-\right]k\notag\\*
&\quad-i\omega r_+\left[2-12r_-+(2\sigma-i\omega)(1+2r_-)\right]\notag\\*
&\quad-1-q_\pm-2\sigma(1+3r_-)\notag\\*
&\quad+\sigma^2\left[16+8r_--(15-38r_-+26r_-^2)r_+^{-3}\right]\notag\\*
&\quad+\left[\ell(\ell+1)+13\right]r_-,\notag\displaybreak[0]\\
\tilde\delta_k
&=\left[-k^2+2(3+i\omega-\sigma)k\right.\notag\\*
&\qquad\left.-(9-4i\omega\sigma-6\sigma+6i\omega)\right]r_-.
\label{eq:rn_four_term_coefficients}
\end{align}
The horizon exponent $\sigma$ is given in Eq.~\eqref{eq:rn_radial_series}, and $q_\pm$ is defined in
Eq.~\eqref{eq:rn_effective_potentials}, with the sign corresponding
to the chosen master equation.

Applying Gaussian elimination to Eq.~\eqref{eq:four_term_recurrence}
gives the reduced coefficients of Eq.~\eqref{eq:rn_recurrence_step}.
For $k=0,1$, we set
$\alpha_k=\tilde\alpha_k$, $\beta_k=\tilde\beta_k$, and
$\gamma_k=\tilde\gamma_k$. For $k\geq2$,
\begin{equation}
\begin{aligned}
\alpha_k&=\tilde\alpha_k,\\
\beta_k&=\tilde\beta_k-\alpha_{k-1}\frac{\tilde\delta_k}{\gamma_{k-1}},\\
\gamma_k&=\tilde\gamma_k-\beta_{k-1}\frac{\tilde\delta_k}{\gamma_{k-1}}.
\end{aligned}
\label{eq:gaussian_elimination}
\end{equation}
These relations reproduce Eq.~(17) of Ref.~\cite{Leaver:1990zz}
and apply when the elimination denominators $\gamma_{k-1}$
are nonzero.

For the minimal solution of Eq.~\eqref{eq:rn_recurrence_step}, the first coefficient
ratio is
\begin{equation}
\frac{a_1}{a_0}=-\cfrac{\gamma_1}
{\beta_1-\cfrac{\alpha_1\gamma_2}
{\beta_2-\cfrac{\alpha_2\gamma_3}{\beta_3-\cdots}}}.
\label{eq:rn_minimal_ratio}
\end{equation}
Inserting this ratio into the initial condition,
Eq.~\eqref{eq:rn_initial_relation}, gives
\begin{equation}
J(\omega)=\beta_0+\alpha_0\frac{a_1}{a_0}=0.
\label{eq:rn_characteristic_construction}
\end{equation}
Where the continued fraction converges, Eq.~\eqref{eq:rn_characteristic_construction}
is Leaver's uninverted characteristic equation ($n=0$)~\cite{Leaver:1990zz}.
Here, $n$ labels the inversion and $k$ the series coefficients.

In the numerical calculations, we terminate the denominator at
$\beta_N$, where $N$ is the truncation depth. This gives the finite
approximant $J_N(\omega)$. The loss-based pipelines minimize
$\mathcal{L}_N(\omega)=|J_N(\omega)|$. Increasing $N$ tests convergence toward the
infinite-fraction condition.


\end{document}